# Where does the quantum step sit? Wave–particle duality in light–matter interaction

Sangam Banerjee[*]
Saha Institute of Nuclear Physics, 1/AF Bidhannagar, Kolkata 700064, India.
email: sangam.banerjee@saha.ac.in

## Abstract

Wave–particle duality is traditionally introduced as an unavoidable paradox: light propagates as an extended wave in classical optics, yet appears to act as a stream of discrete energy packets ($h\nu$) in the photoelectric effect, Compton scattering and blackbody radiation. This article traces where the discrete step physically originates in each light–matter interaction. Starting from J. J. Thomson's kink construction for an accelerating charge and the standing-wave boundary conditions of confined electrons, we show that light is generated as an extended electromagnetic field with a continuous wavefront and propagates as such. Using intermediate-level electromagnetism and semiclassical quantum mechanics, we show that the photoelectric threshold and zero-delay emission, the intensity-independent Compton shift and Planck's blackbody spectrum follow when a classical wave drives transitions within quantized matter. The same steps ($h$) appear in purely material systems, such as the low-temperature heat capacity of solids, superconducting flux quantization and Bose–Einstein condensates, where no light is exchanged. We then examine single-atom correlation experiments: antibunching, beam-splitter anticorrelation and Hong–Ou–Mandel interference. Their non-classical statistics ($g^{(2)}(0) < 1,\ \alpha < 1$) show that the emitted field cannot be described as an unquantized classical wave. In a single-transition emission event, the extended field carries one indivisible unit of energy $h\nu$, without requiring that unit to be localized. It is spread over the whole wavefront and is absorbed at one place by one confined atom. This is an interpretive reading: for the effects of Sections 4 to 6 the classical-field results agree with the standard ones, and where the field is quantized it is standard quantum optics. The apparent duality is thus read as a confusion between two things: the extended propagation of the field, and the indivisible unit in which confined matter exchanges energy with it. Single-electron interference, the wave origin of the uncertainty principle and the directionality of laser beams are noted briefly.

## 1 Introduction

We meet light twice. In an electromagnetism course it is a wave: it interferes, diffracts and is polarized. In a modern-physics course it becomes a particle: the photoelectric effect, Compton scattering and blackbody radiation are presented as proof that light comes in packets of energy $h\nu$. The two pictures are then joined under the name “wave–particle duality”, and we are left to accept that light is both.

[*] Ex-Senior Professor of Saha Institute of Nuclear Physics, Kolkata, India.

This article takes a different route through the same experiments. It asks one question of each: *where does the step (quantum-ness) sit?* In every case the answer is that the step sits in the confined (quantized) matter that exchanges energy with the light: in the bound electron, in the free electron's own wave, in the resonators of a cavity wall. The constant $h$ appears through the matter's own frequency-energy relation, $E = h\nu$, and for these three effects the light's role is to drive the exchange: a classical wave suffices. Section 8 then shows where the classical description stops: the field of a single atom carries exactly one unit $h\nu$ and is not a classical wave, yet it remains an extended field, and no experiment examined here requires a localized particle.

The route is as follows. Section 2 starts with J. J. Thomson’s picture [1] of how an accelerated charge makes a kink in its field lines. The kink spreads as an expanding shell, which is light, and from the geometry follow the $1/r$ field, the $sin\theta$ pattern and Larmor’s formula. Section 3 shows how a bound charge, a standing pattern, can hold only certain energies, why it emits at the difference of two of them, and how the Franck–Hertz [2] experiment shows these steps with no light present. Sections 4, 5 and 6 treat the photoelectric effect, Compton scattering and blackbody radiation as a classical wave acting on quantized matter. Section 7 shows that the same step (quantum-ness) appears in matter alone: in the heat capacity of solids, in the flux through a superconducting ring and in a gas cooled to one wave. Section 8 turns to modern correlation experiments such as antibunching, beam-splitter anticorrelation, and Hong–Ou–Mandel interference, that are routinely cited as proof of light particles, and sets them beside classical wave phenomena. Single-atom experiments (antibunching, beam-splitter anticorrelation, Hong–Ou–Mandel interference) show that the field emitted by one confined atom carries a single indivisible unit of energy $h\nu$, spread over its whole wavefront. Such a field is not a classical wave, but it is also not a localized particle. A brief concluding note (Section 9.2) connects this picture to single-electron interference, the wave basis of the uncertainty principle, and the coherent superposition behind directional laser beams.

Three statements of status. First, the accounts in Sections 4 to 6 rest on the semiclassical theory of Wentzel [3], Schrödinger [4], Lamb and Scully [5] and on Planck’s [6] own argument. What is offered here is their assembly into one picture, with the place of the step $h$ made explicit. More generally, the reading offered here adds no new predictions: for the effects of Sections 4 to 6 the classical-field results agree with the standard ones, and where the field is quantized (Section 8) it is standard quantum optics. Only the interpretation changes. Several of its ingredients, a semiclassical treatment of matter and the view that a photon is not a localized particle, are known to specialists. The aim of this article is to bring them together in one connected and checkable account for readers who meet wave–particle duality only as a slogan. Second, the experiments of Section 8 are widely claimed to prove that light is composed of particles. We argue that they prove something narrower: that the field of a single atom has exactly one unit of energy, which is absorbed whole by one confined absorber. Light is born as an extended field with a continuous wavefront which is spatially extended, but the field need not have a uniform amplitude across it, and stays extended until it is absorbed. Third, the scope is stated plainly: the paper concerns what propagates (an extended field, never a corpuscle). It does not claim local realism, which Bell tests exclude (Section 8.3).

The mathematics is kept at the level of an intermediate course in electromagnetism and quantum mechanics, and each derivation has been kept short enough.

## 2 Light as a wave: Thomson’s kink

### 2.1 A charge at rest and a charge in uniform motion

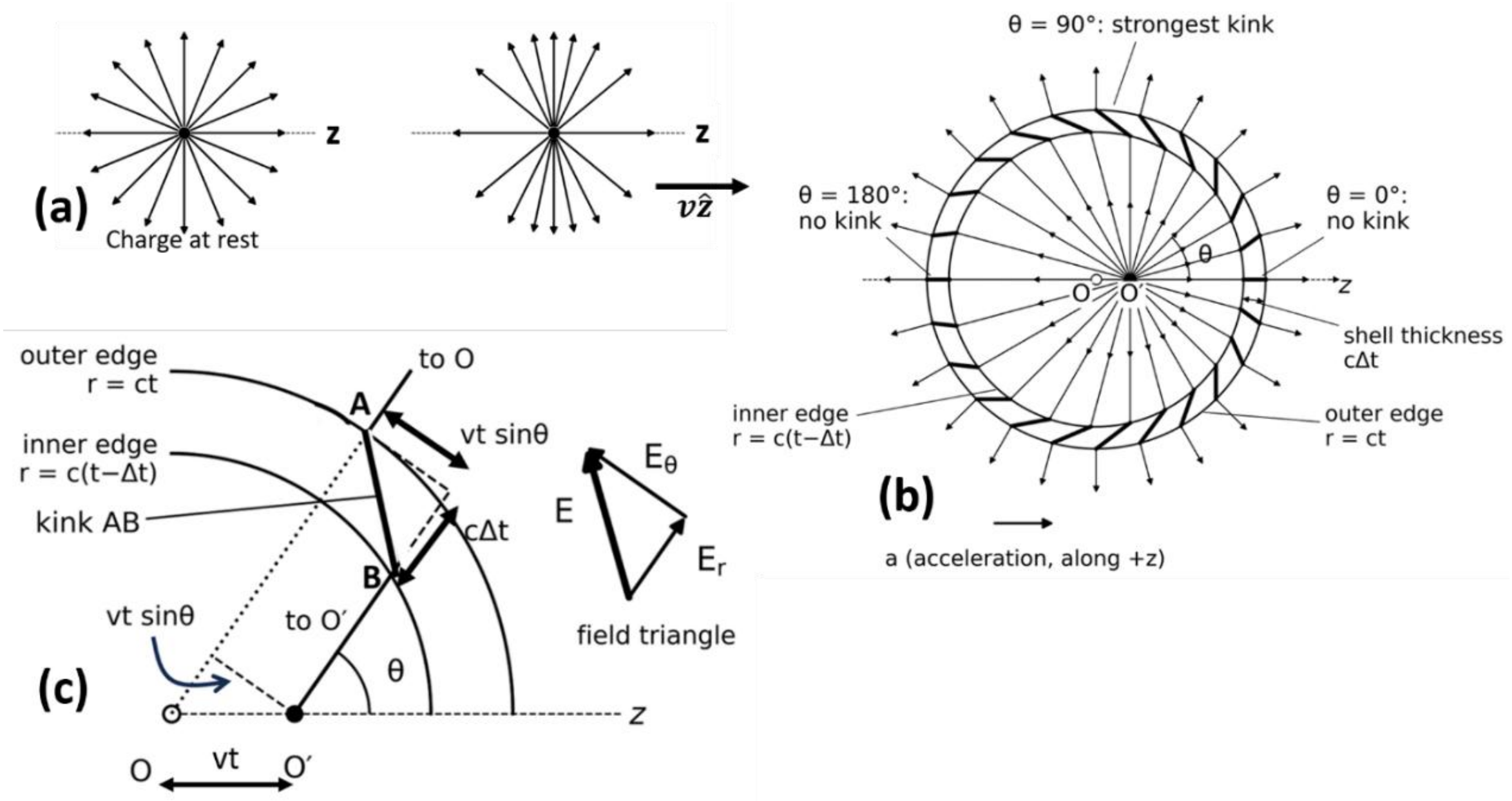

**Figure 1. Fields of moving and accelerated charges, and Thomson’s kink construction.** (a) A charge at rest (left) and a charge moving at constant velocity $v < c$ (right). In both cases the field lines point away from the charge’s present position and the pattern carries its energy with it, so no radiation occurs. (Drawn for $v \approx 0.87c,\ \gamma = 2$, so that the effect is visible.) (b) A charge that was at rest at O and was briefly accelerated, shown at a later time. Outside the shell the field lines still point to O. Inside they point to the new position O′. Within the thin shell, of thickness $c\Delta t$, each line has a kink. The kinks are absent along the axis of acceleration ($\theta = 0°, 180°$) and strongest at $\theta = 90°$. Displacements are exaggerated. Thick segments mark the kinks. (c) Enlarged view of one field line (displacement exaggerated). The outer line (pointing to O) and the inner line (pointing to O′) are separated by a perpendicular distance $vtsin\theta$. They are joined by the kink AB across the shell thickness $c\Delta t$. The displacement triangle (sides $c\Delta t$ and $vtsin\theta$) is similar to the field triangle (sides $E_r$ and $E_\theta$), because the field inside the kink lies along AB. Hence $E_\theta/E_r = vtsin\theta/(c\Delta t)$, which gives the $1/r$ radiation field of Eq. (2.3).

A point charge $q$ at rest at the origin has the Coulomb field

$$E_0 = q/(4\pi\varepsilon_0 r^2)\hat{r} \tag{2.1}$$

The field lines run straight outward, and nothing changes with time. If the charge moves with constant velocity $v < c$, the whole pattern moves with it: every field line still points away from the charge’s present position (Fig. 1a). At speeds close to $c$ the lines crowd toward the plane perpendicular to the motion (as will be discussed below), and for $v \ll c$ the pattern is almost spherical. In both cases the pattern is steady, carries its energy with it, and radiates nothing. *A charge radiates only when it accelerates.*

## 2.2 Acceleration makes a kink

To see how, follow a thought experiment due to J. J. Thomson [1, 7]. A charge at rest at O is accelerated during a short interval $\Delta t$ to a small speed $v$ ($v \ll c$), and then moves uniformly. At a later time $t \gg \Delta t$, changes in the field have spread outward at the speed $c$ only, so three regions appear (Fig. 1b):

1. **Outside** ($r > ct$): the news has not arrived. The field lines still point to the original position O.

2. **Inside** ($r < c(t - \Delta t)$): the field has adjusted. The lines point radially to the charge’s present position O′, a distance $vt$ from O.

3. **In the shell** ($c(t - \Delta t) < r < ct$): field lines cannot break in empty space (Gauss’s law), so each outer line must join the corresponding inner line. Every line has a *kink*. This joining is a geometrical construction for visualizing the field change, rather than a literal motion of individual field lines.

The kinks form a spherical shell of thickness $c\Delta t$ that moves outward at the speed $c$. Inside the shell the field has a transverse component $E_\theta$, perpendicular to the direction of travel. *This travelling shell of transverse field is the electromagnetic wave.*

## 2.3 The geometry of the kink

Take one field line leaving the charge at angle $\theta$ from the direction of motion (Fig. 1c). The outer line (pointing to O) and the inner line (pointing to O′) are parallel and a perpendicular distance $vt\sin\theta$ apart. The kink AB joins them across the shell thickness $c\Delta t$, and the field inside the kink points along AB. The field triangle ($E_r, E_\theta$) is therefore similar to the displacement triangle ($c\Delta t, vt\sin\theta$):

$$E_\theta/E_r = (vt\sin\theta)/(c\Delta t) \tag{2.2}$$

Substituting $t = r/c$, $a = v/\Delta t$ (the acceleration) and $E_r = q/(4\pi\varepsilon_0 r^2)$ gives the radiation field

$$E_\theta = qa\sin\theta/(4\pi\varepsilon_0 c^2 r) \tag{2.3}$$

with $a$ evaluated at the retarded time $t - r/c$. It points along $+\hat{\theta}$, that is, *opposite to the sideways part of the acceleration* (because the kink segment $AB$ must slant *backward,* away from the direction of acceleration). Three features follow directly from the geometry:

- **It falls as 1/r**, against $1/r^2$ for the Coulomb field, because the slant of the kink grows in proportion to $r$. The ratio $E_\theta/E_r = ar\sin\theta/c^2$ reaches 1 at $r = c^2/(a\sin\theta)$, and beyond that the radiation field dominates. For any distance greater than this crossover radius ($r > c^2/(a \sin\theta)$), the ratio $E_\theta/E_r$ becomes greater than $1$. Beyond this boundary, the transverse radiation field is stronger than the electrostatic Coulomb field and carries energy away independently and that is why starlight reaches Earth across light-years, even though the static field of an individual charge falls as $1/r^2$ and cancels in a neutral star.

- **It is proportional to the acceleration.** If $a = 0$, then $E_\theta = 0$.

- **It is strongest at 90°** to the acceleration and zero along it ($\theta = 0°$ and $180°$).

## 2.4 The magnetic field and the travelling pulse

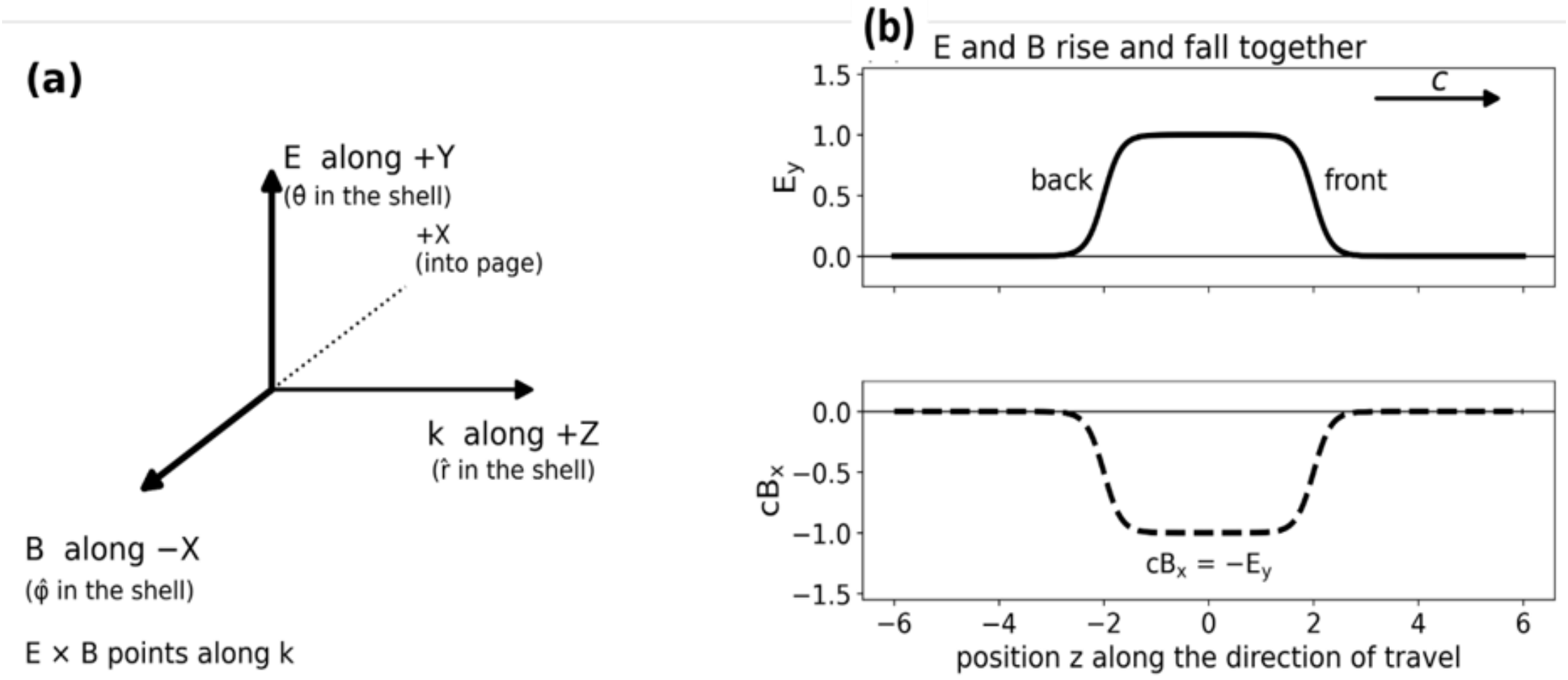

**Figure 2. The E–B–k triad and the pulse profile.** (a) The right-handed set of directions for a radiated pulse. The electric field $E$ points along $+Y$ ($\hat{\theta}$ in the shell), the magnetic field B along $-X$ ($\hat{\varphi}$ in the shell), and the direction of propagation $k$ along $+Z$ ($\hat{r}$ in the shell). (b) Snapshot of $E_y$ (top) and $cB_x = -E_y$ (bottom) along the direction of travel, for a pulse moving to the right at speed $c$. The two fields have the same shape: they rise at the front, stay constant through the pulse, and fall at the back together. Their energy densities are equal at every point. The magnetic curve is dashed.

Where the shell passes, the electric field at a fixed point rises, stays constant and falls. A changing electric field produces a magnetic field, and a changing magnetic field produces an electric field (Maxwell’s equations are the laws used here). Because a flat pulse with $\vec{E} = E_y(z,t)\hat{y}$ varies only along $z$, Faraday’s law ($\nabla \times \vec{E} = -\partial\vec{B}/\partial t$) ensures that the induced magnetic field points purely along $\hat{x}$, so $\vec{B} = B_x(z,t)\hat{x}$. Consequently, the two curl equations for $\vec{E}$ and $\vec{B}$ reduce to:

$$\partial E_y/\partial z = \partial B_x/\partial t \tag{2.4}$$

$$\partial B_x/\partial z = \mu_0\varepsilon_0\partial E_y/\partial t \tag{2.5}$$

Eliminating $B_x$ (by differentiating (2.4) with respect to $z$ and using (2.5) gives $\partial^2 E_y/\partial z^2 = \mu_0\varepsilon_0\partial^2 E_y/\partial t^2$) gives a wave equation with speed:

$$c = 1/\surd(\mu_0\varepsilon_0) \tag{2.6}$$

A pulse moving in +z has the form $E_y = f(z - ct)$. Equation (2.4) then gives $\partial B_x/\partial t = f'(z - ct)$. Integrating with respect to $t$, and taking $B = 0$ before the pulse arrives, gives $B_x = -f(z - ct)/c$, that is,

$$B_x = -E_y/c \tag{2.7}$$

So, $E$ and $B$ are perpendicular to each other and to the direction of travel, with $E \times B$ along it (Fig. 2). In the shell, B has magnitude $E_\theta/c$. The electric and magnetic energy densities are equal at every point, $u_E = \varepsilon_0 E^2/2$ and $u_B = B^2/(2\mu_0) = u_E$, and the two fields *rise and fall together*, as the kinetic and potential energy do in a pulse travelling on a stretched string. The energy flows forward at the speed $c$, since the Poynting vector is

$$S = E \times B/\mu_0 = (u_E + u_B)c \tag{2.8}$$

(Note: here $\varepsilon_0$ is hidden inside B for waves: $B = E/c = E\sqrt{\mu_0\varepsilon_0}$).

## 2.5 Radiated power: Larmor’s formula

The total energy density in the shell is

$$u = u_E + u_B = \varepsilon_0 {E_\theta}^2 = q^2a^2sin^2\theta/(16\pi^2\varepsilon_0c^4r^2) \tag{2.9}$$

(The Coulomb field is perpendicular to $E_\theta$, so there is no cross term, and its energy falls as $u_{\text{Coulomb}} \propto (E_r)^2 \propto (1/r^2)^2 = 1/r^4$ and is negligible far away.) A ring of the shell at angle $\theta$ has volume $dV = 2\pi r^2c\Delta tsin\theta d\theta$, so the energy in the shell is

$$W = \int_0^\pi udV = [q^2a^2\Delta t/(8\pi\varepsilon_0c^3)]\int_0^\pi sin^3\theta d\theta = q^2a^2\Delta t/(6\pi\varepsilon_0c^3) \tag{2.10}$$

using $\int_0^\pi sin^3\theta d\theta = 4/3$. This energy was radiated during the time Δt, so

$$P = W/\Delta t = q^2a^2/(6\pi\varepsilon_0c^3) \tag{2.11}$$

which is *Larmor’s formula* [8].

Since the power $dP$ passing through a tiny patch of area $dA$ on that sphere is $dP = S\,dA$. In spherical coordinates, the area of a small patch on a sphere is proportional to $r^2$ times the solid angle $d\Omega$ (where $d\Omega = \sin\theta\ d\theta\,d\phi$ with bounds $\theta$ from 0 to $\pi$, and $\phi$ from 0 to $2\pi$): $dA = r^2d\Omega$. Using $S = uc$, we get the angular distribution $dP/d\Omega = q^2a^2sin^2\theta/(16\pi^2\varepsilon_0c^3)$ and using the total power $P$ as the sum of all power radiated across an entire closed sphere, we integrate the angular distribution over the full solid angle $\Omega$: $P = \int \frac{dP}{d\Omega}d\Omega = \int k\sin^2\theta\,d\Omega$ where $k = q^2a^2/(16\pi^2\varepsilon_0c^3)$. And we should note here that because $u \propto 1/r^2$ and the area $\propto r^2$, the energy in the expanding shell is conserved.

For a charge oscillating as $x = x_0 cos\omega t$, the acceleration is $a = -\omega^2 x_0 cos\omega t$, and using Larmor’s formula Eq. (2.11) and $\langle \cos^2(\omega t) \rangle = 1/2$ the average power is

$$\langle P \rangle = q^2 \omega^4 {x_0}^2 / (12\pi\varepsilon_0 c^3) \tag{2.12}$$

Note: Because the oscillating electric dipole moment amplitude is $p_0 = qx_0$, this formula is often written as $\langle P \rangle = p_0^2 \omega^4 / 12\pi\varepsilon_0 c^3$.

**Digression:** Key Differences between Radiation vs. Coulomb Power:

| Feature | Radiation Power (Acceleration Field) | Coulomb Power (Velocity Field) |
| --- | --- | --- |
| **Source** | Caused by acceleration ($a$) of the charge. | Caused by the presence and velocity ($v$) of the charge. |
| **Field Strength Falloff** | Falls off slowly as $1/r$. | Falls off quickly as $1/r^2$. |
| **Energy Flux ($S$) Falloff** | Falls off as $1/r^2$. | Falls off as $1/r^4$. |
| **Total Power at Infinity** | *Constant* (independent of radius $r$). | *Zero* (vanishes as $r \to \infty$). |
| **Physical Behaviour** | Energy *detaches* and travels away forever as light/waves. | Energy *stays attached*, moving along with the charge like a cloud. |

## 2.6 What this gives us

In the classical description, light is a continuous wave produced whenever a charge accelerates. Its amplitude is proportional to the acceleration, and an oscillating charge emits a wave at its own frequency $\omega$. So, the colour of the light a source emits is set by how its charges move, and charges move as the matter in which they sit allows. The next sections ask what that matter allows, and that is where the quantum enters.

# 3 Quantization lives in matter

## 3.1 Free and bound charges

Section 2 showed that an accelerated charge emits a classical wave of its own frequency. What decides the frequencies a source can emit? A *free* charge can move in any way, so it emits a continuous range of frequencies, as in bremsstrahlung, where a charge is decelerated by a nucleus, and in synchrotron radiation, where a charge is bent along a curved path. A *bound* charge cannot move in any way it likes, and atoms emit only sharp lines. The difference lies in how the charge is allowed to move.

## 3.2 Bound charges as standing patterns

A guitar string, a drumhead and a Chladni plate vibrate only in certain patterns, the standing waves that fit their boundaries. A bound electron is described in the same way by a wave that must fit its confinement. For a wave confined between two walls a distance L apart, the pattern needs a node at each wall, so $L = n\lambda/2 \quad (n = 1,2,3,\ldots)$. With the de Broglie relation $p = h/\lambda$, which electron diffraction has confirmed [9, 10], the energy is

$$E_n = p^2/2m = n^2h^2/(8mL^2) \tag{3.1}$$

Discrete energies follow from the boundary condition (Fig. 3a). Whereas, for hydrogen, the same reasoning with the Coulomb attraction gives the observed levels [11,12] (see digression below)

$$E_n = -13.6eV/n^2 \tag{3.2}$$

The analogy with Chladni plates explains why the levels are discrete, and the Schrödinger equation, with $h$, gives their values. A plate also has discrete modes, but at high frequencies they are so closely spaced that the plate seems to respond to any frequency. The lowest levels of an atom are widely spaced, which is why atoms have sharp lines.

**Digression:** ($E$ of an electron bound in a hydrogen atom is the sum of its kinetic energy ($K$) and electrostatic potential energy ($U$): $E = K + U = \frac{1}{2}mv^2 - \frac{e^2}{4\pi\varepsilon_0 r}$. The Coulomb electrostatic force provides the necessary centripetal acceleration to keep the electron in a circular orbit: $\frac{mv^2}{r} = \frac{e^2}{4\pi\varepsilon_0 r^2}$ gives $E = -\frac{e^2}{8\pi\varepsilon_0 r}$. Bohr hypothesized that the electron can only orbit at specific distances where its angular momentum ($mvr$) is an integer multiple of reduced Planck's constant ($\hbar = \frac{h}{2\pi}$): $mvr = n\hbar \Longrightarrow v = \frac{n\hbar}{mr}$ $where$ $(n = 1,2,3,\ldots)$ now solve for the allowed radii $r_n$: $m\left(\frac{n\hbar}{mr}\right)^2\frac{1}{r} = \frac{e^2}{4\pi\varepsilon_0 r^2} \Longrightarrow r_n = \frac{4\pi\varepsilon_0\hbar^2n^2}{me^2} = a_0n^2$ where $a_0 \approx 0.529Å$ is the Bohr radius. The calculation yields $E_n = -\frac{e^2}{8\pi\varepsilon_0\left(\frac{4\pi\varepsilon_0\hbar^2n^2}{me^2}\right)}$ where $\frac{me^4}{32\pi^2\varepsilon_0^2\hbar^2} \approx 2.179 \times 10^{-18}$ Joules. Convert Joules into Electron-Volts (eV), divide by the charge of an electron ($1.602 \times 10^{-19}$ J/eV): $\frac{2.179 \times 10^{-18}\text{J}}{1.602 \times 10^{-19}\text{J/eV}} \approx 13.6$ eV). (Note: Bohr's condition is equivalent to fitting $n$ de Broglie wavelengths around a circle, $2\pi r = n\lambda$ with $\lambda = h/mv$. It gives the correct hydrogen energies. The circular orbit is only a picture used in the Bohr model. The actual hydrogen ground-state wavefunction is spherically symmetric and has zero orbital angular momentum.)

## 3.3 A standing pattern does not radiate

A classical electron circling a nucleus would accelerate, radiate by Eq. (2.11), and spiral into the nucleus in about $10^{-11}s$ (see digression below). A standing pattern is different. Its charge distribution *does not change* in time, so nothing accelerates and, by Section 2, nothing radiates. Radiation requires a pattern that changes.

**Digression:** To calculate how an electron would spiral into the nucleus under classical physics, we combine *Newton's laws of motion* for a circular orbit with *Larmor's formula* for the energy lost by an accelerating charge. $U = -\frac{e^2}{8\pi\varepsilon_0 r}$. Differentiating this total energy with respect to time gives the rate of change of energy as the radius changes: $\frac{dU}{dt} = \frac{e^2}{8\pi\varepsilon_0 r^2}\frac{dr}{dt}$ **(1)** The power $P$ lost is given by Larmor's formula: $P = -\frac{dU}{dt} = \frac{e^2a^2}{6\pi\varepsilon_0 c^3}$. Since the orbit is nearly circular, the acceleration is purely centripetal: $a = \frac{v^2}{r} = \frac{e^2}{4\pi\varepsilon_0 mr^2}$. Squaring this acceleration and substituting it back into Larmor's formula gives: $\frac{dU}{dt} = -\frac{e^2}{6\pi\varepsilon_0 c^3}\left(\frac{e^2}{4\pi\varepsilon_0 mr^2}\right)^2 = -\frac{e^6}{96\pi^3\varepsilon_0^3m^2c^3r^4}$ **(2)**. Equating **(1)** and **(2)** and simplifying the constants and terms on both sides isolates the variables: $r^2dr = -\frac{e^4}{12\pi^2\varepsilon_0^2m^2c^3}dt$. We integrate the radius from its initial starting distance (the Bohr radius, $r = a_0 \approx 5.3 \times 10^{-11}$m) down to the nucleus ($r = 0$) over a total collapse lifespan $\tau$: $\int_{a_0}^{0} r^2\,dr = -\frac{e^4}{12\pi^2\varepsilon_0^2m^2c^3}\int_0^{\tau} d\,t$. Solving directly for the total collapse time $\tau$: $\tau = \frac{4\pi^2\varepsilon_0^2m^2c^3a_0^3}{e^4} \approx 1.56 \times 10^{-11}$seconds

### 3.4 Light is emitted at the difference of two energies

Suppose the electron is in a mixture of two patterns 1 and 2:

$$\psi = c_1\psi_1e^{-iE_1t/\hbar} + c_2\psi_2e^{-iE_2t/\hbar}$$

The charge density $|\psi|^2$ then contains a cross term that oscillates at the *difference* frequency

$$\nu = (E_2 - E_1)/h \tag{3.3}$$

This oscillating charge is a source of the kind treated in Section 2, so it radiates a classical wave at the frequency $\nu$. This is how Schrödinger himself pictured emission [11], and it accounts for the Ritz combination principle: spectral lines are differences of energy levels. For example, the red line of hydrogen comes from $n = 3$ and $n = 2$: $\nu = cR(1/2^2 - 1/3^2)$, with $R = 1.097 \times 10^7m^{-1}$, and $1/\lambda = \nu/c$ which gives $\lambda = 656nm$. The discrete energies belong to the *patterns of the atom*. The emitted light is a continuous classical wave, whose frequency is the beat frequency of Eq. (3.3). A pure excited eigenstate has a static charge density and does not radiate classically; the oscillating charge needs the superposition of Eq. (3.3). Real spontaneous decay from an excited state is usually attributed to coupling with the vacuum field, and the Lamb shift is cited as evidence for that coupling. The semiclassical picture used here treats the emitted wave at the level of the average field and does not claim to account for these effects. Section 8 deals with the case where the quantum nature of the emitted field is observable.

### 3.5 The decay takes time

A classical oscillating charge $x = x_0cos\omega t$ radiates the mean power $\langle P \rangle = e^2\omega^4{x_0}^2/(12\pi\varepsilon_0c^3)$ (Eq. 2.12) and holds the energy $E = m\omega^2{x_0}^2/2$. The rate at which the oscillator loses mechanical energy $(-dE/dt)$ must be equal to the radiated power: $\frac{dE}{dt} = -\langle P \rangle = -\frac{e^2\omega^4 x_0^2}{12\pi\varepsilon_0 c^3}$ and using $x_0^2 = \frac{2E}{m\omega^2}$. Then $dE/dt = -E/\tau$

$$\tau = 6\pi\varepsilon_0 mc^3/(e^2\omega^2) \tag{3.4}$$

For $\lambda = 500nm$ $(\omega = 3.8 \times 10^{15}s^{-1})$ this gives $\tau \approx 11ns$, the same order as the measured lifetimes of excited atomic states. Emission is therefore the gradual decay of an oscillating pattern, and not an instantaneous jump. This is a classical oscillator estimate; actual atomic lifetimes depend on the transition dipole matrix element and its coupling to the electromagnetic field.

### 3.6 The Franck–Hertz experiment: energy lost in steps, with no light involved

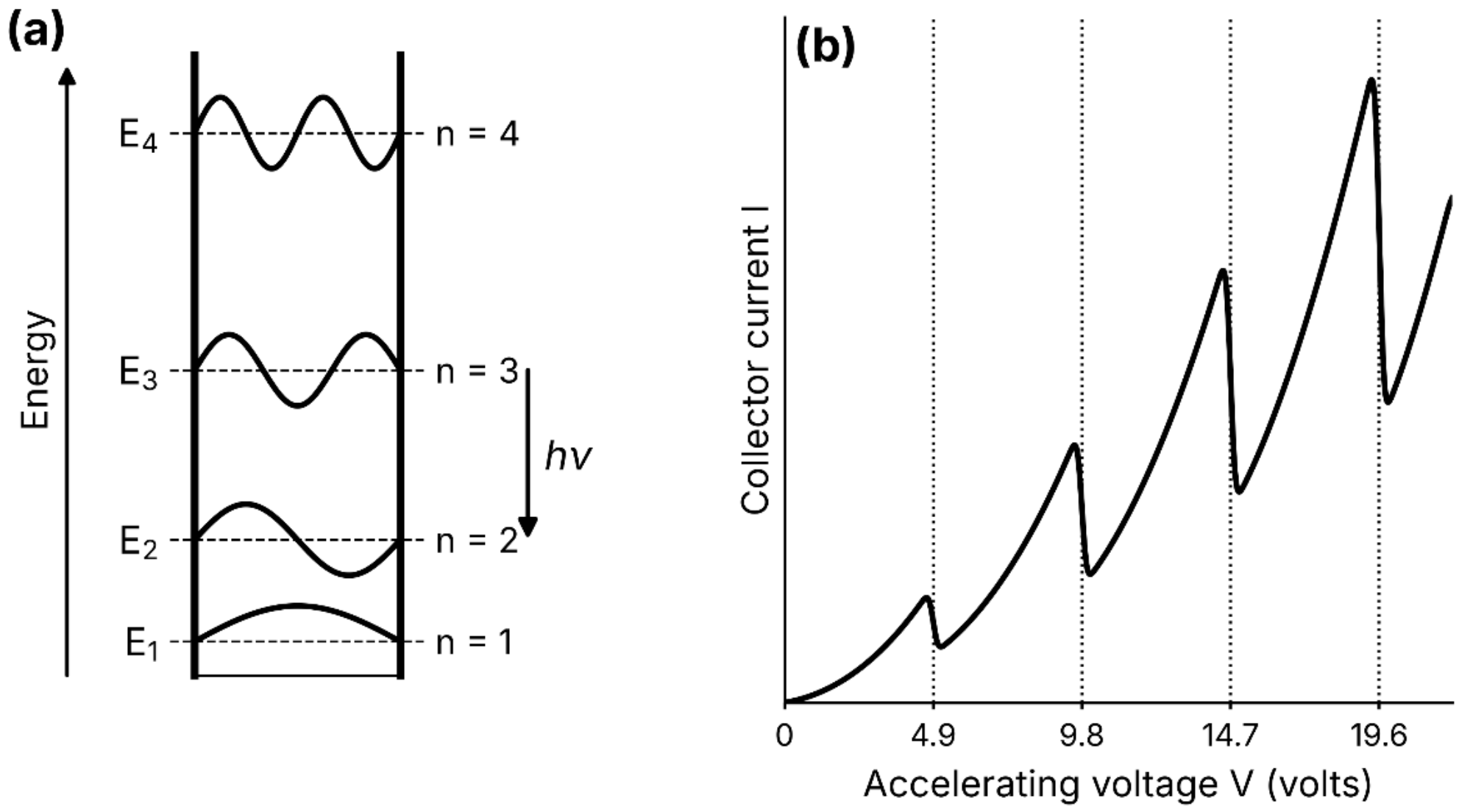

**Figure 3. Standing patterns and the Franck–Hertz experiment.** (a) Standing-wave patterns of a charge confined between two walls: the pattern with n half-wavelengths has the energy $E_n \propto n^2$, drawn at each level. A transition from n = 3 to n = 2 emits light of frequency $\nu = (E_3 - E_2)/h$ (arrow). (b) Collector current against accelerating voltage in mercury vapour (schematic). The current falls sharply at multiples of 4.9 V, where the electrons give 4.9 eV to a mercury atom.

Electrons are accelerated through a voltage V in mercury vapour, and the current reaching a collector is measured [2]. The current drops sharply at $V = 4.9V, 9.8V, 14.7V$, and so on (Fig. 3b). The explanation is that an electron with less than $4.9eV$ can only bounce elastically off a mercury atom and loses almost nothing. At $4.9eV$ it gives up exactly that energy to the atom, which moves from its ground state to its first excited state. The electron can then no longer reach the collector, and the current falls. At $9.8V$ the electron loses $4.9eV$ twice, and the pattern repeats. Afterwards the excited atoms emit ultraviolet light at $254nm$, as Eq. (3.3) says: $\lambda = hc/4.9eV = 1240eV \cdot nm/4.9eV \approx 253nm$.

Light plays no part in the energy loss. The electron and the atom exchange energy directly, and the amounts are fixed by the atom’s own levels. *The steps (quantum-ness) belong to the atom*, and light appears only afterwards, as the wave emitted by the relaxing pattern.

### 3.7 What we have so far

A bound charge can exist only in certain patterns, and its energy takes discrete values. Energy is exchanged between these patterns, with other matter as in the Franck–Hertz experiment, or with light as in the next sections. In the semiclassical description used in Sections 4 to 6, the emitted light is a classical wave; Section 8 tests where that description holds. The next three sections test this idea on the three effects that are most often taken to prove that light is made of particles: the photoelectric effect, Compton scattering and blackbody radiation.

## 4 The photoelectric effect

### 4.1 The facts

When light falls on a metal surface, electrons are emitted. Four facts have been established by experiment [13,14]:

1. Below a threshold frequency $\nu_0$ no electrons are emitted at ordinary intensities, however intense the light.

2. Above the threshold, the maximum kinetic energy of the electrons is $K_{max} = h\nu - W$, where $W$ is the work function of the metal. It depends on the frequency and not on the intensity. A plot of $K_{max}$ against $\nu$ is a straight line of slope $h$, which Millikan used to measure $h$ (see Fig. 4).

3. The number of electrons emitted per second is proportional to the intensity.

4. Emission begins without a measurable delay, even in very dim light.

The usual conclusion is that light consists of particles of energy $h\nu$. What the experiment shows directly is that *energy is exchanged between the light and the metal in steps of* $h\nu$. That is a statement about the exchange. It does not require the incoming wave to be divided. In the account below, the step $h\nu$ belongs to the electron, and the light can be treated as a classical wave.

### 4.2 A classical wave acting on a quantized electron

Let the light be a classical wave, $E(t) = E_0 cos(2\pi\nu t)$, acting on an electron in the metal. The electron has allowed states with energies $E_i$ (bound, inside the metal) and free states with $E_f > 0$ (outside), as in Section 3. The wave acts on it as a perturbation,

$$H' = eE_0 x cos(2\pi\nu t) = (eE_0 x/2)\left(e^{-i2\pi\nu t} + e^{+i2\pi\nu t}\right)$$

The state of energy $E$ has a wave function that oscillates in time at the frequency $E/h$. In time-dependent perturbation theory, the wave can move the electron from state $i$ to state $f$ only if the drive is in step with the difference of the two oscillations:

$$E_f = E_i + h\nu \tag{4.1}$$

This is a *resonance condition*: the light frequency must equal the beat frequency of two of the electron’s own wave patterns (Fig. 4a). The rate of transitions is given by Fermi’s golden rule [3, 5, 15]:

$$w = (2\pi/\hbar)|M|^2\rho(E_f), \text{ with } |M|^2 \propto {E_0}^2 \propto intensity \tag{4.2}$$

where $\rho(E_f)$ is the density of final states.

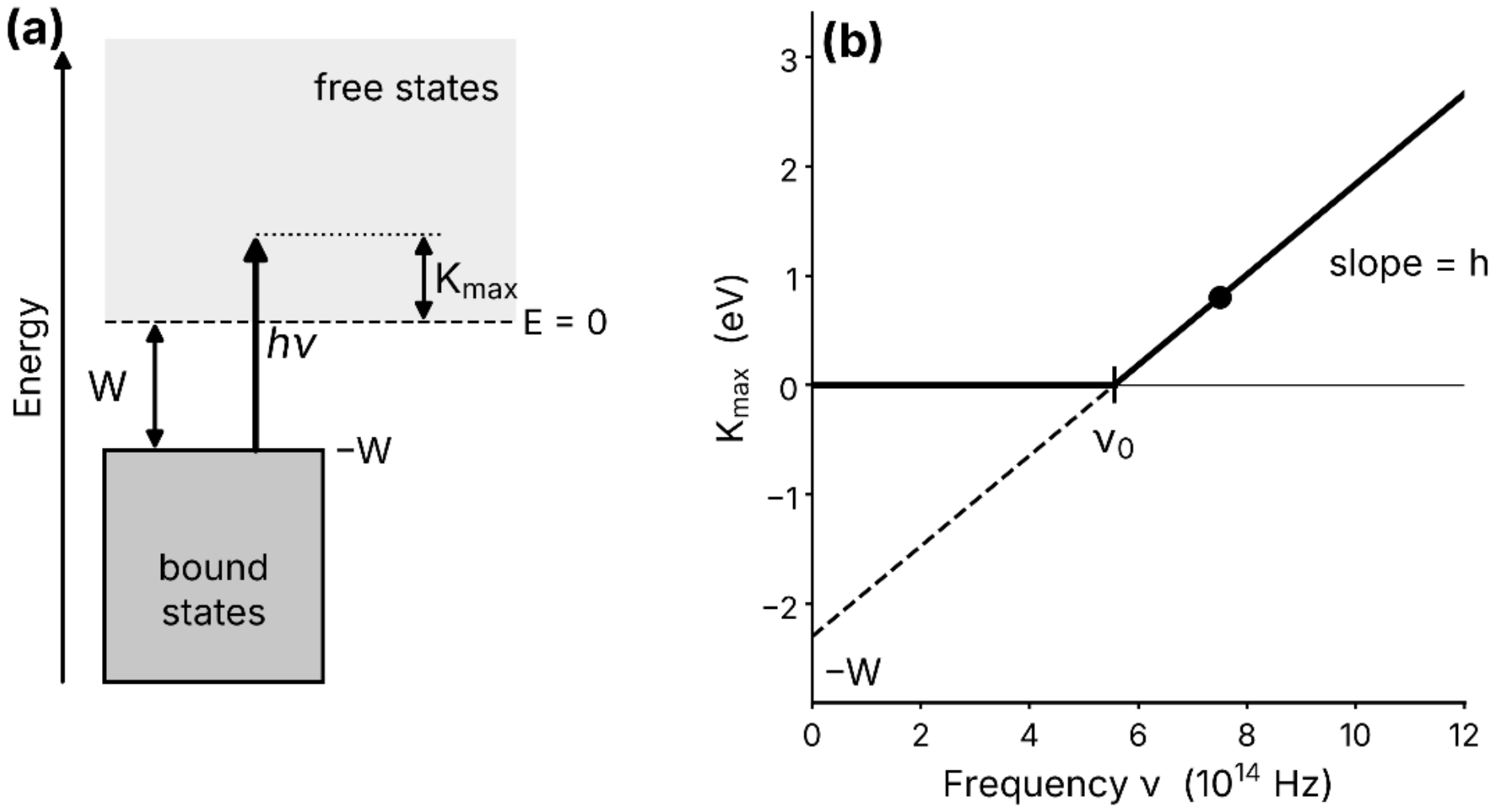

**Figure 4. The photoelectric effect.** (a) The bound states of the metal lie below $E = 0$, and the free states form a continuum above it. The most weakly bound electrons lie at $-W$. The light drives a transition of energy $h\nu$ from $-W$ to a free state, and the electron leaves with $K_{max} = h\nu - W$. (b) $K_{max}$ against the light frequency $\nu$ for sodium ($W = 2.3eV, \nu_0 = 5.6 \times 10^{14}Hz$): there is no emission below $\nu_0$, and above it a straight line of slope $h$. The dashed line continues to $\nu = 0$, where $K_{max} = -W$. The dot marks 400 nm light ($\nu = 7.5 \times 10^{14}Hz$, $K_{max} = 0.8eV$). The line does not depend on the intensity.

### 4.3 Reading the four facts

- **Threshold.** The most weakly bound electron in the metal has $E_i = -W$. To reach a free state ($E_f \geq 0$), Eq. (4.1) needs $h\nu \geq W$. Below that, no free final state is available, and the wave can only scatter the electron.

- **$K_{max} = h\nu - W$.** This is Eq. (4.1) for the most weakly bound electrons. Electrons from deeper levels emerge with less energy. The intensity does not appear in Eq. (4.1), so it cannot change $K_{max}$. The slope $h$ is the frequency–energy relation $E/h$ of the electron’s own wave (Fig. 4b).

- **Current proportional to intensity.** The rate (4.2) is proportional to ${E_0}^2$, that is, to the wave intensity. The intensity sets how often an electron is ejected, and never with how much energy (a greater number of electrons are interacting with increase in light intensity).

- **A resonance with a continuum.** Above the threshold frequency $\nu_0$ $(= W/h)$, the free states form a continuum, so every frequency finds a final state. That is why there is a threshold and not a narrow band of frequencies. An oscillator whose amplitude builds up under a drive behaves differently: the energy it gains would grow with the intensity, and in the measurements it does not.

Example: sodium has $W \approx 2.3eV$. The threshold wavelength is $\lambda_0 = hc/W = 1240eV \cdot nm/2.3eV \approx 540nm$. For light of $400nm(3.1eV),\ K_{max} = 3.1 - 2.3 \approx 0.8eV$, whether the light is bright or dim (Fig. 4b).

## 4.4 No delay

If an atom had to collect energy from the wave falling on its own area, dim light would need a long time. Take $I = 1\mu W/m^2$ beam: an atom-sized area A ($A = 10^{-19}m^2$) receives $10^{-25}W$ ($P = IA$), and a $2.3eV$ electron would need weeks (Time required = Energy/Power = $2.3eV/10^{-25}\text{J/s} = 3.7 \times 10^{-19}\text{J}/10^{-25}\text{J/s} = 3.7 \times 10^6$ seconds ~ 43 days). The semiclassical theory does not work that way. Eq. (4.2) gives each atom a small *probability per unit time*, and the illuminated patch contains an enormous number of atoms. Suppose a $1cm^2$ patch absorbs only $10^{-11}W$ of $400nm$ light. The energy exchanged in each event is $h\nu = 5 \times 10^{-19}J$, so events occur at a mean rate (Rate $= 10^{-11}\text{J/s}/5 \times 10^{-19}\text{J/event}$) of about $2 \times 10^7$ per second, and the mean waiting time for the first event is about $50ns$. The arithmetic is the same as counting quanta. *What differs is what is counted: transitions of the electron, not particles of light.*

At the extreme intensities of pulsed lasers, an electron can take several steps of $h\nu$ and escape with the sum. These multi-step emissions are higher-order terms of the same perturbation theory. *The Energy Condition:* As long as the combined energy of the absorbed steps meets the work function requirement ($n \cdot h\nu > W$, where $n$ is the number of steps), the electron escapes.

## 4.5 Summary

The wave supplies the drive, and the electron's own pattern supplies the discrete energies. For this effect a classical wave suffices, and the quantum ingredient is the electron's wave, with its frequency $E/\hbar$. The same rule applies to a one-quantum field: the probability of ejection is proportional to the local intensity, and at most one electron, with energy $h\nu - W$, is released by the whole field. Section 8 returns to what other experiments say about the nature of light itself.

# 5 Compton scattering

## 5.1 The observation

When X-rays are scattered by electrons in a light target such as graphite, the scattered radiation contains a component of *longer wavelength*. Compton found that the shift depends only on the scattering angle $\theta$ [16]:

$$\lambda' - \lambda = (h/mc)(1 - cos\theta) \tag{5.1}$$

where m is the electron mass and $h/mc = 2.43pm$ (derivation of Eq. (5.1) is shown below). The shift does not depend on the intensity, on the wavelength, or on the target material. For the molybdenum $K\alpha$ line ($\lambda = 71.1pm$) scattered through $90°$, $\lambda' = 71.1 + 2.43 = 73.5pm$, a shift of $3.4\%$.

A classical wave driving a free charge produces Thomson scattering, at the *same* frequency as the incident wave. The usual conclusion is that light behaves as a particle that collides with the electron. The account below shows that Eq. (5.1) follows from the matching of waves.

## 5.2 A wave carries momentum

A classical wave carries momentum as well as energy. Its momentum density is $S/c^2$, where $S$ is the Poynting vector of Section 2 (momentum density $(\vec{g})$ = Mass density × velocity = $(u \cdot c/c^2)\hat{n}$ using $m = E/c^2$), and it exerts a pressure on whatever absorbs or reflects it. Radiation pressure was measured directly by Lebedev and by Nichols and Hull in 1901 [17, 18]. A wave therefore does push a charge it falls on. The question is how large the resulting shift is. If the recoil speed came from the wave’s radiation pressure, the shift would grow with the intensity. The observed shift does not. We need a matching condition with no intensity in it.

## 5.3 Phase matching of waves

An electron is a wave, with the frequency and wave vector set by its energy and momentum, as in Section 3:

$$\omega_e = E/\hbar, \qquad k_e = p/\hbar$$

The incident wave $(k, \omega)$ and the scattered wave $(k', \omega')$ beat together and form an interference pattern that moves through space, with wave vector $k - k'$ and frequency $\omega - \omega'$ (Fig. 5). The electron’s wave is diffracted by this moving pattern, and the diffraction occurs only if the phases match at every point and every time. This is the Bragg condition for a moving grating [4], and it gives

$$p' = \hbar(k - k'), \quad E' - E = \hbar(\omega - \omega') \tag{5.2}$$

These look like the conservation laws of momentum and energy. Here they are *matching conditions between waves*. Eq. (5.2) is the usual conservation of energy and momentum written in wave language. Its purpose here is to show where the intensity-independence of the shift comes from, and not to replace the standard derivation.

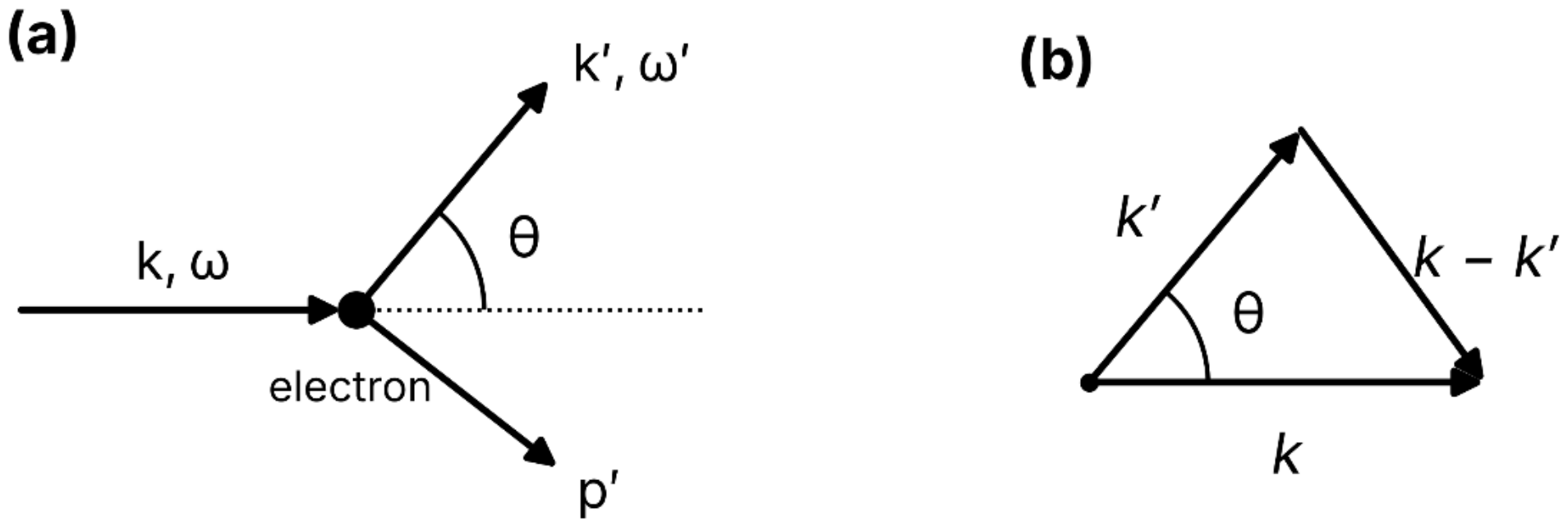

**Figure 5. Geometry of Compton scattering.** (a) A wave of wave vector $k$ and frequency ω is scattered by an electron through the angle $\theta$ into the wave $k', \omega'$, and the electron recoils with momentum $p'$. (b) The wave-vector triangle $k = k' + (k - k')$, where $\hbar(k - k') = p'$ is the momentum fixed by the matching conditions, Eq. (5.2). Together with the energy condition, this triangle gives Eq. (5.3).

For an electron initially at rest, $E = mc^2$, the final electron has $E' = mc^2 + \hbar(\omega - \omega')$ and $E'^2 = p'^2c^2 + m^2c^4$. With $|k| = \omega/c$ and $|k'| = \omega'/c$, and using Eq. (5.2) we have

$$m^2c^4 + 2mc^2\hbar(\omega - \omega') + \hbar^2(\omega - \omega')^2 = \hbar^2(\omega^2 + \omega'^2 - 2\omega\omega' cos\theta) + m^2c^4$$

The Left-Hand Side comes from the Conservation of Energy (Scalars) and the Right-Hand Side comes from the Conservation of Momentum (Vectors) where momentum is a 3D vector pointing in different directions before and after the collision at a scattering angle $\theta$, thus, one must use vector subtraction. The $m^2c^4$ terms cancel, as do the $\hbar^2(\omega^2 + \omega'^2)$ terms, leaving

$$2mc^2\hbar(\omega - \omega') = 2\hbar^2\omega\omega'(1 - cos\theta),$$

so,

$$1/\omega' - 1/\omega = (\hbar/mc^2)(1 - cos\theta) \tag{5.3}$$

With $\omega = 2\pi c/\lambda$, this is exactly Eq. (5.1), since $2\pi\hbar = h$.

### 5.4 The same result as a Doppler shift

The result can be pictured as a Doppler shift. The electron’s wave pattern acts as a moving grating, and the incident light is reflected from it. The charge-density ripple of the electron's wave moves with the group velocity of the two-wave beat pattern, $v_g = (\omega - \omega')/|k - k'|$, that is, the speed at which the interference of the waves (k, ω) and (k′, ω′) travels. It is fixed by the matching conditions (5.2); non-relativistically it is half of the electron's recoil velocity. (It is a difference quotient Δω/Δk of two waves, not the derivative dω/dk of a single wave, which would give the full recoil velocity). The incident light reflected from this moving ripple is Doppler shifted. For backscattering, this provides an equivalent picture of the result, not an independent derivation, since the value of $v_g$ itself follows from the energy-momentum relation of the electron (see digression below).

**Digression:** From Eq. (5.2) and Fig. 5b: $\mathbf{k} - \mathbf{k}' = \mathbf{k}'_e$. *(Multiplying by $\hbar$ turns this directly into conservation of momentum:* $\mathbf{p}_\gamma - \mathbf{p}'_\gamma = \mathbf{p}'_e$*)*. Because the electron is recoiling, its matter wave oscillates at a higher frequency $\omega'_e$ than its rest frequency $\omega_e = \frac{mc^2}{\hbar}$. The charge-density ripple moves like a traveling wave at the beat frequency $\omega'_e - \omega_e$. To keep the reflected light in phase over time, the light's frequency drop must equal this beat frequency: $\omega - \omega' = \omega'_e - \omega_e$. *(Multiplying by $\hbar$ turns this directly into conservation of energy: $\hbar\omega - \hbar\omega' = E'_e - mc^2$).* A traveling ripple of spatial wavevector $\mathbf{k}'_e$ and temporal frequency $\Delta\omega_e = \omega'_e - \omega_e$ moves with the group velocity of the beat pattern: $v_g = \frac{\Delta\omega_e}{|\mathbf{k}'_e|} = \frac{\omega - \omega'}{|\mathbf{k} - \mathbf{k}'|}$. The grating speed $v_g$ is locked strictly by the frequencies and angles. In the rest frame of the moving grating, the incoming light (frequency $\omega$) is redshifted by the relativistic Doppler formula: $\omega_{\text{grating}} = \omega\sqrt{\frac{1-\beta}{1+\beta}}$ where $\beta = \frac{v_g}{c}$. The grating reflects this frequency $\omega_{\text{grating}}$ back toward the lab. Because the source (grating) is moving away from the lab at speed $v_g$, the light gets Doppler-shifted a second time: $\omega' = \omega_{\text{grating}}\sqrt{\frac{1-\beta}{1+\beta}} = \omega\left(\frac{1-\beta}{1+\beta}\right)$. To see the algebra cleanly without messy trigonometry, we will look at backscattering ($\theta = 180°$), where the light bounces straight backward ($\boldsymbol{k} \rightarrow -\boldsymbol{k}'$) and the grating pattern moves straight forward at speed $v_g$. From the phase-matching condition for backscattering ($|\mathbf{k} - \mathbf{k}'| = \frac{\omega + \omega'}{c}$), the grating's dimensionless speed $\beta$ is: $\beta = \frac{v_g}{c} = \frac{\omega - \omega'}{\omega + \omega'}$. Substitute this $\beta$ into the double-Doppler formula: $\frac{1-\beta}{1+\beta} = \frac{\omega'}{\omega}$. Using the relativistic energy-momentum relation for the electron grating fixes the exact value of $\omega - \omega'$. For a general scattering angle, the geometry is more complicated because the incident and scattered wavevectors have different magnitudes in Compton scattering. The simple bisector construction therefore applies only to an equal-magnitude idealization, not to the actual general-angle Compton geometry. In this equal-magnitude idealization, the angle ($\psi$) between the incident direction and the normal to the reflecting plane satisfies $\cos\psi = \sin(\theta/2)$. Only the component of the grating velocity normal to the reflecting plane changes the reflected frequency; motion parallel to the plane produces no Doppler shift. The moving-mirror relation is then $\omega' = \omega\frac{1 - \beta\sin(\theta/2)}{1 + \beta\sin(\theta/2)}$, where $\beta = \frac{v_g}{c} = \frac{\omega - \omega'}{c|\mathbf{k} - \mathbf{k}'|}$. This relation illustrates the Doppler mechanism for the equal-magnitude idealization; it is not an exact derivation of the general-angle Compton shift. For backscattering, where $\theta = 180°$, it reduces to the double-Doppler result derived above. The exact general-angle Compton shift follows instead from the phase-matching and energy-momentum calculation in Section 5.3: $\frac{1}{\omega'} - \frac{1}{\omega} = \frac{\hbar}{mc^2}(1 - \cos\theta)$. Using $\omega = 2\pi c/\lambda$ and $2\pi\hbar = h$, this gives $\Delta\lambda = \frac{h}{mc}(1 - \cos\theta)$, which is Eq. (5.1).

## 5.5 What the result says

- **The shift depends only on the angle.** The matching conditions (5.2) contain no field amplitude, so the shift cannot depend on the intensity.

- **The constant h belongs to the electron.** It enters through the electron’s own wave, $\omega_e = E/\hbar$.

- **Why the electron is the scatterer.** A wave scatters from a charge in proportion to $(q^2/m)^2$. Per electron, this is about $4 \times 10^5$ times the scattering of a carbon nucleus, whose charge $Ze$ and mass $M$ give $(Z^2e^2/M)^2$ (the ratio is $(M/Z^2m)^2$, with $M = 12u, Z = 6$ and $m$ the electron mass).

- **The shifted and the unshifted line.** If an electron’s binding is weak compared with the energy transferred, it recoils alone, and the shifted line results. If it is held so tightly that it cannot be released, the binding forces pass the recoil on to the whole atom, so the mass in Eq. (5.1) is that of the atom: for carbon it is about 22,000 times larger ($M_C/m_e \approx 12 \times 1836 \approx 22{,}000$), and the shift is smaller by the same factor, about $10^{-7} nm$ (*since* $h/(M_C c) = 2.43 pm/22{,}000 \approx 10^{-4} pm$), far too small to resolve. This gives the unshifted line that Compton observed alongside the shifted one.

- **The intensity at each angle.** The Klein–Nishina angular distribution is the relativistic quantum result for Compton scattering, obtained using Dirac's theory [19]. It describes the angular dependence of the scattering cross-section; the phase-matching argument above addresses the wavelength shift, not the full angular cross-section.

**Digression:** Bothe–Geiger [20] coincidences (see section 8.2 Compton coincidences). In 1925 Bothe and Geiger found that a recoil electron and the scattered X-rays are registered together, event by event, within the resolving time of the counters. This excluded the proposal of Bohr, Kramers and Slater, in which energy and momentum are conserved only on average. A classical field acting on one electron gives the shift and the angular distribution on average over many events, but it does not by itself say, event by event, in which direction the scattered energy and the recoil go together. That needs a joint electron–field description in which the scattered field and the recoil belong to one event. What the experiment excludes is independent, merely statistical scattering; it does not require localized light. Section 8.2 returns to this.

## 5.6 Summary

The Compton shift is usually presented as proof that light is a particle. It follows instead from the matching of the incident wave, the scattered wave and the electron’s own wave. For the mean shift a classical wave suffices, and the quantum ingredient is again the electron's wave, with its frequency $E/\hbar$. More generally, the description of optical phenomena in terms of electromagnetic fields, either semiclassically or through quantized normal modes of the field, is well established in quantum optics [15, 21]. Thus, the mean wavelength shift follows from the matching of waves, without a collision picture. The event-by-event correlation between recoil and scattered field requires a joint description (Section 8.2).

# 6 Blackbody radiation

## 6.1 The problem

A hollow cavity at temperature T, its walls in equilibrium with the radiation inside, glows with a spectrum that depends only on T and not on the material of the walls (Kirchhoff). Classically, each standing-wave mode of the cavity holds the average energy $kT$, and the number of modes grows as $\nu^2$. This gives the Rayleigh–Jeans law (derived below),

$$u(\nu) = 8\pi\nu^2 kT/c^3 \tag{6.1}$$

which grows without limit at high frequency (the “ultraviolet catastrophe”). The measured spectrum peaks and then falls.

## 6.2 Where the quantization enters

Because the spectrum does not depend on the wall material, a model wall will do. Planck chose to model it as a set of charged oscillators (“resonators”) of every frequency [6]. In Planck's model the radiation in the cavity is treated as a classical wave, and the energy of the wall resonators is quantized: a resonator of frequency ν can have the energies

$$E_n = nh\nu, \quad n = 0,1,2,\ldots \tag{6.2}$$

This is the same idea as Section 3. The walls are made of bound charges, whose patterns change only in discrete steps. In Planck's model the quantization lies in the walls.

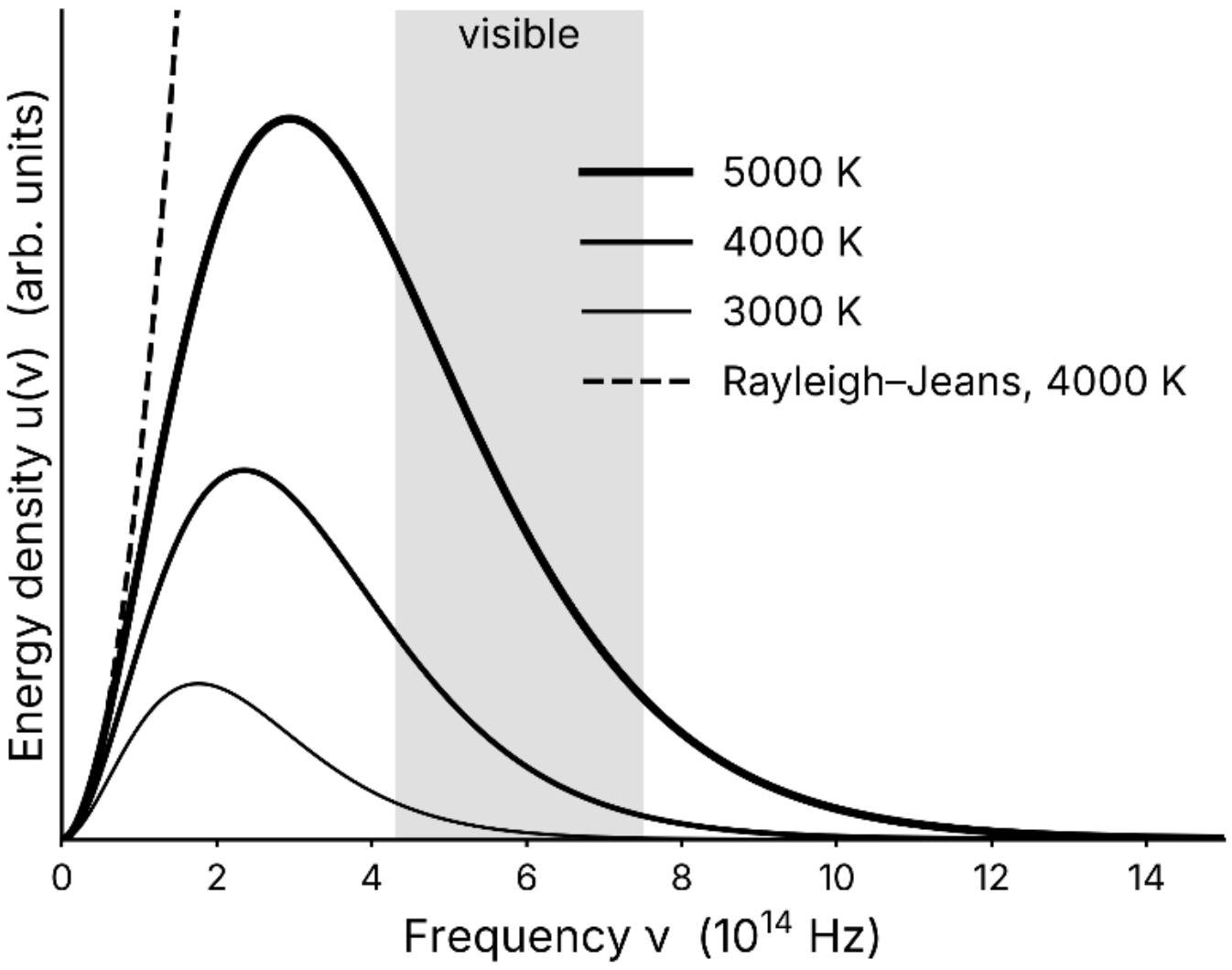

**Figure 6. Planck’s law.** Energy density of cavity radiation per unit frequency at $3000K, 4000K$ and $5000K$ (solid curves). The dashed curve is the Rayleigh–Jeans law for $4000K$. It agrees with Planck’s law at low frequency and rises without limit at high frequency. The shaded band marks the visible range. The peaks move to higher frequency as the temperature rises, as Wien’s displacement law requires.

## 6.3 Step 1: counting the wave modes

Standing waves in a cubical box of side L fit a whole number of half-wavelengths along each edge, $L = n\lambda/2 \quad (n = 1,2,3,\ldots)$ and $k = 2\pi/\lambda = \pi n/L$. For any light wave in a vacuum, angular frequency $\omega$ is related to wavenumber $k$ by the speed of light ($\omega = ck$). Since $\omega = 2\pi\nu$, substitute both expressions: $2\pi\nu = c\left(\frac{\pi}{L}n\right)$. A mode labelled by the three positive integers $(n_x, n_y, n_z)$ has frequency

$$\nu = (c/2L)R, \text{ with R} = \surd\left({n_x}^2 + {n_y}^2 + {n_z}^2\right)$$

The number of modes up to frequency ν is the number of grid points in one octant of a sphere of radius $R = 2L\nu/c$, which is $(1/8)(4/3)\pi R^3$. Differentiating gives $(\pi/2)R^2 dR$ for the range $d\nu$. Multiplying by 2 for the two polarizations, and dividing by the volume $L^3$, the number of modes per unit volume is

$$N(\nu)d\nu = (8\pi\nu^2/c^3)d\nu \tag{6.3}$$

According to the classical equipartition theorem, every standing-wave mode acts like a 1D harmonic oscillator with two degrees of freedom (electric energy + magnetic energy). Each degree of freedom gets $\frac{1}{2}kT$, giving an average thermal energy of $\langle E \rangle = kT$ per mode. Multiply the mode density $N(\nu)$ by $kT$ to get the spectral energy density $u(\nu)$ i.e., Eq. (6.1).

## 6.4 Step 2: the average energy of a resonator

The probability that a resonator of frequency $\nu$ is in the state $n$ at temperature T is proportional to $e^{-nh\nu/kT}$ (Boltzmann). Write $x = e^{-h\nu/kT}$. The average energy is

$$\langle E \rangle = h\nu\Sigma nx^{\mathrm{n}}/\Sigma x^{\mathrm{n}} = h\nu \cdot x/(1 - x) = h\nu/\left(e^{h\nu/kT} - 1\right) \tag{6.4}$$

using $\Sigma x^{\mathrm{n}} = 1/(1 - x)$ and $\Sigma nx^{\mathrm{n}} = x/(1 - x)^2$. For $h\nu \ll kT$ this reduces to $kT$, the classical value. For $h\nu \gg kT$ it is about $h\nu e^{-h\nu/kT}$, far smaller than $kT$: a wall at temperature T can excite a resonator by a step $h\nu$ much larger than $kT$ only with probability of order $e^{-h\nu/kT}$, thus, a wall at temperature $T$ cannot supply steps of size hν that are much larger than $kT$.

## 6.5 Step 3: combining

A charged oscillator in equilibrium with radiation radiates by Larmor’s formula (Section 2), and Planck used this radiation damping to tie the energy U of the oscillator to the energy density of the field at its frequency [6]:

$$u(\nu) = (8\pi\nu^2/c^3)U(\nu) \tag{6.5}$$

With $U = \langle E \rangle$ from Eq. (6.4):

$$u(\nu) = (8\pi h\nu^3/c^3) \cdot 1/\left(e^{h\nu/kT} - 1\right) \tag{6.6}$$

This is *Planck’s law* (Fig. 6). Its two factors have separate origins. The $\nu^2$ comes from counting waves in a box, which belongs to the wave. The extra factor $h\nu/\left(e^{h\nu/kT} - 1\right)$ comes from the discrete energy steps of the wall resonators, in Planck's model.

## 6.6 Checks

- **Low frequency (hν ≪ kT):** Eq. (6.6) reduces to the Rayleigh–Jeans law (6.1) (Fig. 6).

- **High frequency (hν ≫ kT):** it falls as $\nu^3 e^{-h\nu/kT}$, so there is no ultraviolet catastrophe. For example, at $T = 300K$, $kT = 0.026eV$, and for green light (500 nm, hν = 2.5 eV) the factor $e^{-h\nu/kT}$ is about $e^{-96} \approx 10^{-42}$. That is why objects at room temperature do not glow visibly (Fig. 6).

- **The peak** (Wien’s displacement law) lies at $\lambda_{max}T = 2.898 \times 10^{-3} m \cdot K$. For the Sun ($T \approx 5800K$) this gives $\lambda_{max} \approx 500nm$, in the middle of the visible range. At $1000K$ it gives $2.9\mu m$, in the infrared, with a red tail, which is why heated metal glows red (Fig. 6).

- **The total emitted power** follows the Stefan–Boltzmann law, $\propto T^4$, as one can show by integrating Eq. (6.6) over frequency (see digression below).

**Digression:** The total energy density $u$ is the integral of the spectral energy density over all possible frequencies $\nu$: $u = \int_0^\infty u(\nu)d\nu = \frac{8\pi h}{c^3} \int_0^\infty \frac{\nu^3}{e^{\frac{h\nu}{kT}}-1} d\nu$. We define a dimensionless variable $x$: $x = \frac{h\nu}{kT} \Longrightarrow \nu = \left(\frac{kT}{h}\right)x$, differentiating both sides gives the differential element $d\nu$: $d\nu = \left(\frac{kT}{h}\right)dx$. Since the integration limits for $\nu$ are $0$ to $\infty$, the limits for $x$ remain $0$ to $\infty$. Thus, $u = \left(\frac{8\pi k^4}{c^3h^3}\right)T^4 \int_0^\infty \frac{x^3}{e^x-1}dx$. $u = \left(\frac{8\pi k^4}{c^3h^3}\right)T^4\left(\frac{\pi^4}{15}\right) = \left(\frac{8\pi^5k^4}{15c^3h^3}\right)T^4$. Since the total emittance or radiated power $P$ from a blackbody surface is directly proportional to the total energy density ($P = \frac{c}{4}u$), this immediately yields the standard *Stefan–Boltzmann law*: $P = \sigma T^4$ *(where* $\sigma = \frac{2\pi^5k^4}{15c^2h^3}$ *is the Stefan–Boltzmann constant).*

### 6.7 Summary

In Planck's model the cavity radiation is a classical wave whose modes are counted as in any box, and the steps of size $h\nu$ belong to the walls. As in the photoelectric effect and in Compton scattering, $h$ then enters through the matter. The next section shows the same thing happening in solids and in matter at low temperature, where no light is involved at all.

*What this account does and does not show*: Through Eq. (6.5) the mode energy of the field inherits the thermal distribution of the resonator steps $h\nu$. Planck radiation also exists where there are no walls, for example the cosmic microwave background, so the spectrum alone cannot tell us whether the steps belong to the walls or to the field modes; Planck's law follows from either reading. Einstein's fluctuation formula (Section 8.2) bears on this question: its term proportional to ρ is present for radiation without walls, which points to discrete energy content in the field modes themselves.

## 7 Quantum matter: steps and waves without light

The last four sections placed the quantum in the matter and treated the light as a classical wave. This section looks at matter on its own, where no light is involved. The same constant $h$ appears in three more ways: in the heat held by a solid, in the flux through a superconducting ring, and in a gas of atoms cooled until it becomes one wave.

### 7.1 Heat capacity of solids (Einstein, 1907)

Classically, each atom in a solid vibrates in three directions, and each direction holds the average energy $kT$ ($½kT$ kinetic and $½kT$ potential). The heat capacity per mole is therefore $3R = 24.9J/(mol \cdot K)$, the Dulong–Petit value (see digression below). Many solids at room temperature do come close to it, but diamond has only $6.1J/(mol \cdot K)$ at $300K$, and the heat capacity of every solid falls toward zero as $T \to 0$.

**Digression:** Since the gas constant $R$ is defined as the product of Avogadro's number $N_A$ and the Boltzmann constant $k$ ($R = N_A k$), the internal energy simplifies to $U = N_A \times 6 \times \left(\frac{1}{2}kT\right) = 3N_A kT = 3RT$. Molar heat capacity at constant volume ($C_v$) is defined as the rate of change of internal energy with respect to temperature: $C_v = \frac{dU}{dT} = 3R$: Dulong–Petit Law.

Einstein applied Planck’s idea from Section 6 to the atoms themselves [22]. Treat each vibration as an oscillator of frequency $\nu_E$ whose energy takes only the values $E_n = nh\nu_E$. The average energy of one oscillator is, as in Eq. (6.4),

$$\langle E \rangle = h\nu_E/\left(e^{h\nu_E/kT} - 1\right)$$

The energy of N atoms (3N oscillators) is $U = 3N\langle E \rangle$, and the heat capacity $C = dU/dT$ is

$$C = 3Nkx^2e^{\mathrm{x}}/(e^{\mathrm{x}} - 1)^2, \text{ with } x = \theta_E/T, \;\; \theta_E = h\nu_E/k \tag{7.1}$$

It has two limits (Fig. 7):

- **High temperature (x ≪ 1):** $C \to 3Nk$, the Dulong–Petit value.
- **Low temperature (x ≫ 1):** $C \to 3Nkx^2e^{-x}$, which goes to zero. The steps $h\nu_E$ are too large for the thermal energy to supply.

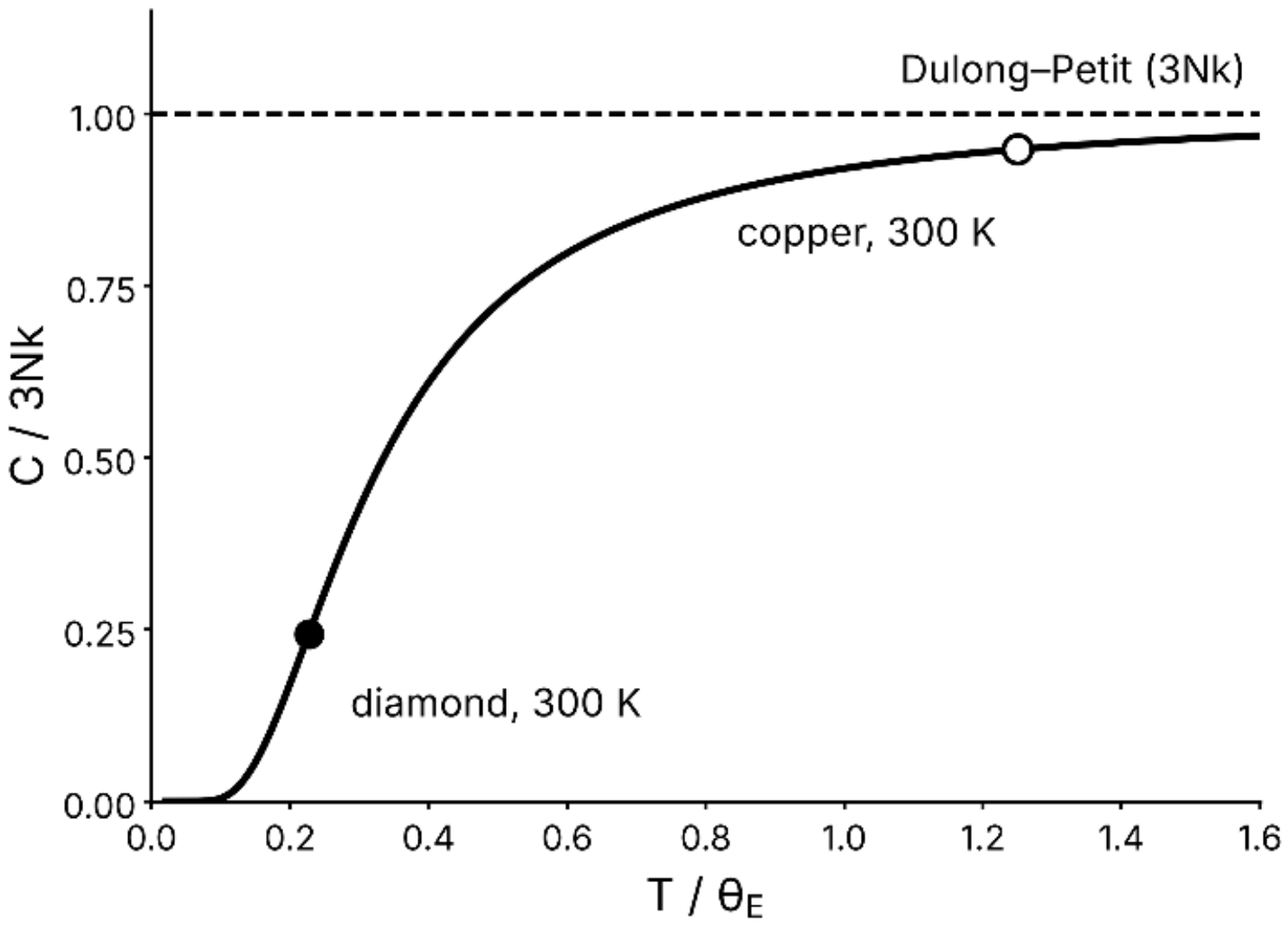

**Figure 7. Einstein’s heat capacity of a solid.** Heat capacity in units of $3Nk$ against $T/\theta_E$, from Eq. (7.1). At high temperature it approaches the Dulong–Petit value (dashed line), and at low temperature it falls to zero. The markers show diamond ($\theta_E = 1320K$) and copper ($\theta_E = 240K$) at $300K$.

For diamond, $\theta_E \approx 1320K$. At $300K$, $x = 4.4$, substituting $x$ and $3Nk = 24.9J/(mol \cdot K)$ in Eq. (7.1) gives $C = 0.24 \times 24.9 = 6.1J/(mol \cdot K)$, in agreement with the measured value. For copper, $\theta_E \approx 240K$, so $x = 0.8$ at $300K$ and $C = 0.95 \times 24.9 = 23.6J/(mol \cdot K)$, close to the Dulong–Petit value.

Einstein used a single frequency. Debye [23] used the whole spectrum of vibrational modes of the solid, which gives the observed $T^3$ law at low temperature. The quanta of lattice vibration are called *phonons*. No light enters this calculation. The energy steps belong to the vibrating lattice, which is matter. This shows that quantization exists in matter independently of light, so the energy steps in Sections 4 to 6 can be assigned to matter. It does not by itself show that the field is unquantized; that question is decided by the experiments of Section 8.

## 7.2 Superconductors:

**One wave for all the electrons.** In a superconductor, electrons form pairs of charge 2e [24], and all the pairs share one wave function,

$$\psi = \sqrt{n_s} e^{i\theta(r)} \tag{7.2}$$

with density $n_s$ and a phase $\theta$. The paired state is separated from the unpaired states by an energy gap, $2\Delta \approx 3.5k_BT_c$ (see Appendix A.1 for this derivation), so a current in a ring can persist without loss for as long as it has been measured.

**Flux quantization.** Consider a closed path once around a superconducting ring, lying deep inside its wall. The wall is much thicker than the penetration depth of the field, so no current flows along this path (superconductors expel magnetic fields from their interior, the Meissner effect). Along this path the phase of $\psi$ changes by $(q/\hbar)\oint A \cdot dl = q\Phi/\hbar$, where $\Phi$ is the magnetic flux through the ring and $q = 2e$, and $A$ is the magnetic vector potential (mechanism known as the Aharonov–Bohm effect [25]). The wave function must come back to itself, so this change must be a multiple of $2\pi$ i.e., $q\Phi/\hbar = 2\pi n$ :

$$\Phi = nh/(2e), \quad n = 0,1,2, \ldots \tag{7.3}$$

The flux comes in units of $\Phi_0 = h/2e = 2.07 \times 10^{-15}Wb$. The experiments of Deaver and Fairbank and of Doll and Näbauer in 1961 confirmed this with a charge of $2e$ [25, 26]. It is the same fitting condition as for a guitar string: a standing wave closes on itself. Thus, since the magnetic flux controls the "wavelength" (phase twist) of the wave around the loop, the ring *automatically adjusts its surface screening currents* to add or subtract magnetic flux until an exact integer number of wavelengths fits around the ring.

**The Josephson effect.** When two superconductors are separated by a thin insulating layer, with a voltage $V$ between them. The phase difference of their two waves changes at the rate $d(\Delta\theta)/dt = 2eV/\hbar$ (because $\omega = E/\hbar$ and $\omega = |d\theta/dt|$), so the current across the layer oscillates at the frequency

$$\nu = 2eV/h \tag{7.4}$$

which is $483.6MHz$ for each microvolt [27]. This relation is so exact that it underlies the realization of the volt. In it, $h$ appears as the frequency of the matter’s own wave. Thus, the frequency of this oscillating current depends *only* on the applied voltage and fundamental constants ($2e/h$), showing that $h$ is an intrinsic property of matter's wave behaviour.

### 7.3 Atoms in a trap: a gas as one wave

A gas of bosonic atoms, cooled until the waves of neighbouring atoms overlap, falls into a single quantum state. For an ideal gas this happens at (see digression for proof below)

$$T_c = \left(2\pi\hbar^2/(mk_B)\right)(n/2.612)^{2/3} \tag{7.5}$$

where $n$ is the density and $m$ the mass of the atom. For $^{87}Rb$ with $n = 10^{19} - 10^{20} m^{-3}$, $T_c \approx 0.08 - 0.4\mu K$. Bose–Einstein condensation was first observed in dilute atomic gases in 1995 [28, 29]. When two condensates are brought together, they form interference fringes, which shows directly that the gas has become a single wave.

The condensates are made and held in traps of magnetic and optical fields. The magnetic fields hold the atoms through their magnetic moments, and the electric field of laser light forms optical traps and lattices in which the atoms sit in a regular array. The condensate is the atoms’ single wave pattern, shaped by the confining field.

**Digression:** *Deriving the Bose–Einstein condensation critical temperature $T_c$ formula*: The particle's kinetic energy is $\epsilon = \frac{\hbar^2}{2m}\left(k_x^2 + k_y^2 + k_z^2\right) = \frac{\hbar^2\pi^2}{2mL^2}R^2$, where $R = \sqrt{n_x^2 + n_y^2 + n_z^2}$ is the distance from the origin in positive integer mode space. This implies $R = \frac{L}{\pi}\sqrt{\frac{2m\epsilon}{\hbar^2}}$. Since as mentioned earlier $n_x, n_y, n_z$ are strictly positive integers, all valid quantum states sit inside the positive one-eighth octant of a sphere of radius $R$. For a macroscopic box, the total number of states $N(\epsilon)$ up to energy $\epsilon$ equals the volume of this octant: $N(\epsilon) = \frac{1}{8}\left(\frac{4}{3}\pi R^3\right) = \frac{\pi}{6}R^3$. *(Note: For spin-0 bosons, there is only 1 spin state per spatial mode. If you were deriving this for spin-1/2 electrons, you would multiply by a spin degeneracy factor of 2)*. Substitute $R = \frac{L}{\pi}\sqrt{\frac{2m\epsilon}{\hbar^2}}$ and $V = L^3$ into $N(\epsilon)$: $N(\epsilon) = \frac{V}{6\pi^2}\left(\frac{2m}{\hbar^2}\right)^{3/2}\epsilon^{3/2}$. The density of states $g(\epsilon)$ is defined as the number of available quantum states per unit energy interval ($\frac{dN}{d\epsilon}$). Take the derivative of $N(\epsilon)$ with respect to $\epsilon$: $g(\epsilon) = \frac{dN(\epsilon)}{d\epsilon} = \frac{V}{6\pi^2}\left(\frac{2m}{\hbar^2}\right)^{3/2}\left(\frac{3}{2}\epsilon^{1/2}\right) = \frac{V}{4\pi^2}\left(\frac{2m}{\hbar^2}\right)^{3/2}\sqrt{\epsilon}$. For an ideal gas of non-interacting bosons of mass $m$ in a *3D* box of volume $V$, the number of particles occupying energy states between $\epsilon$ and $\epsilon + d\epsilon$ is the product of the *density of states* $g(\epsilon)$ and the *Bose–Einstein occupation factor* $f(\epsilon)$: $dN = g(\epsilon)f(\epsilon)\,d\epsilon$, *where Bose–Einstein Distribution:* $f(\epsilon) = \frac{1}{e^{(\epsilon-\mu)/(k_BT)}-1}$. As the gas cools, the *chemical potential* $\mu$ increases toward the ground-state energy ($\epsilon_0 = 0$). Condensation begins at the critical temperature $T_c$ when $\mu = 0$ and all $N$ particles just barely fit into the excited states ($\epsilon > 0$):

$$N = \int_0^\infty g(\epsilon)\frac{1}{e^{\epsilon/(k_BT_c)} - 1}\,d\epsilon = \frac{V}{4\pi^2}\left(\frac{2m}{\hbar^2}\right)^{3/2}\int_0^\infty \frac{\sqrt{\epsilon}}{e^{\epsilon/(k_BT_c)} - 1}\,d\epsilon$$

*(Note: Because $g(0) = 0$, this integral strictly counts only excited states; any extra particles must drop into the $\epsilon = 0$ ground state).* Substitute the dimensionless variable $x = \frac{\epsilon}{k_B T_c}$ (so $\epsilon = k_B T_c x$ and $d\epsilon = k_B T_c \, dx$):

$$N = \frac{V}{4\pi^2} \left( \frac{2mk_B T_c}{\hbar^2} \right)^{3/2} \int_0^\infty \frac{x^{1/2}}{e^x - 1} \, dx$$

This standard definite integral evaluates to $\Gamma\left(\frac{3}{2}\right) \zeta\left(\frac{3}{2}\right)$: where *Gamma function*: $\Gamma\left(\frac{3}{2}\right) = \frac{\sqrt{\pi}}{2}$ and *Riemann zeta function:* $\zeta\left(\frac{3}{2}\right) \approx 2.612$. Divide both sides by volume $V$ to introduce the number density $n = \frac{N}{V}$, and plug in the integral's value:

$$n = \frac{1}{4\pi^2} \left( \frac{2mk_B T_c}{\hbar^2} \right)^{3/2} \left( \frac{\sqrt{\pi}}{2} \times 2.612 \right) = 2.612 \left( \frac{mk_B T_c}{2\pi\hbar^2} \right)^{3/2}$$

Rearranging to isolate $T_c$ gives the exact critical temperature formula:

$$T_c = \frac{2\pi\hbar^2}{mk_B} \left( \frac{n}{2.612} \right)^{2/3}$$

*Notice three points*: (1) That in 3D, the volume of states grows as $R^3 \propto \epsilon^{3/2}$, so its rate of change with energy grows as $\epsilon^{1/2}$. (In 2D, $g(\epsilon)$ is constant; in 1D, $g(\epsilon) \propto 1/\sqrt{\epsilon}$). (2) That $g(0) = 0$. Because the continuum approximation assigns zero density of states right at $\epsilon = 0$, any macroscopic pile-up of bosons in the ground state must be counted separately as $N_0$ when temperatures drop below $T_c$. (3) That $\lambda_{\text{th}} = \sqrt{\frac{2\pi\hbar^2}{mk_B T}}$ is the *thermal de Broglie wavelength* of an atom. Rewriting the equation above gives: $n\lambda_{\text{th}}^3 = 2.612$. This means condensation occurs right when the atomic wave-packets ($\lambda_{\text{th}}$) grow large enough to overlap with the average spacing between atoms ($n^{-1/3}$), locking all atoms into a single macroscopic matter wave.

### 7.4 What these three cases show

In a lattice of atoms, in the electrons of a superconducting ring, and in a gas of atoms in a trap, the matter’s own wave is quantized: its vibrations come in steps $h\nu$, its phase closes on itself after one turn, and its atoms fall into one state. Each time the constant $h$ enters through the matter’s wave. No light is exchanged. This is the same quantization that Sections 4 to 6 found in the photoelectric effect, in Compton scattering and in blackbody radiation.

## 8 Wave or particle? What the experiments say

Sections 4 to 6 showed that three famous effects need no particle of light. Yet single-atom correlation experiments are often presented in textbooks as proof that countable light particles are unavoidable. Quantum optics itself is more careful: it describes them with states of extended field modes. When these experiments are set beside classic wave tests, the pattern is as follows: light propagates and interferes as an extended field; the countable steps belong to the confined atoms that emit and register it; and for single-atom sources the field itself carries exactly one unit $h\nu$, which is why its statistics are non-classical.

Relation to standard quantum optics. The one-quantum field defined here is the object that quantum optics calls a single-photon state of an extended mode. We use the word "field" instead of "photon" to keep attention on what the formalism and the experiments actually show: one indivisible unit of energy $h\nu$ spread over a whole wavefront, with no position or trajectory before detection. Our reading and standard quantum optics make the same predictions. They differ only in what the word "photon" is taken to mean. Here it means the one-unit exchange between the field and a confined absorber, and not a small localized object travelling through space.

## 8.1 Experiments that need the wave

- **Interference.** Young’s two slits (1801) give fringes whose spacing measures the wavelength. Single-photon detections, built up one at a time, still pile up into the same fringes, because the pattern is of the wave. When a single atomic source undergoes one downward energy transition, it launches a one-quantum electromagnetic field that propagates through space, not as a localized bullet but as an extended field passing through both slits simultaneously to form the interference pattern; the fringes show where a detector atom is most likely to absorb the unit (demonstrating that the spatial probability distribution of the extended field varies). The apparent particle-like ‘click’ at a single point on the screen arises because the detector is composed of localized, quantized atoms; once a single detector atom absorbs the one quantum $h\nu$ of the mode, the mode has nothing further to give. Thus, light governs the continuous wave propagation and interference, while the discrete, localized detection belongs entirely to the quantized transitions of matter.

The following tests (speed in water, Fizeau drag, Sagnac, aberration) refute Newton's corpuscles. They are consistency checks: quantum electrodynamics predicts the same results, and they do not discriminate between the present reading and standard quantum optics.

- **Speed in water.** When light enters water at an angle (see Fig. 8a), it bends toward the perpendicular (normal) according to Snell’s law, $\sin\theta_{\text{air}} / \sin\theta_{\text{water}} = n$. Because Newton’s corpuscular model assumed no sideways force acts along the water surface, conservation of parallel momentum ($v_{\text{air}} \sin\theta_{\text{air}} = v_{\text{water}} \sin\theta_{\text{water}}$, sideways speed ($v_x = v \sin\theta$) remains constant) inverted the velocity ratio to $v_{\text{water}}/v_{\text{air}} = n$, forcing light particles to travel *faster* in water ($nc$). Wave optics, by contrast, keeps continuous wavefronts connected across the boundary ($\sin\theta_{\text{air}}/v_{\text{air}} = \sin\theta_{\text{water}}/v_{\text{water}}$, sideways crest spacing ($\Delta x = \frac{v}{\nu \sin\theta}$) remains constant, i.e., frequency $\nu$ does not change), yielding $v_{\text{air}}/v_{\text{water}} = n$ so the wave slows down to $c/n$. Foucault (and independently Fizeau) measured the speed in water in 1850 and found it slower, $c/n$, directly confirming wave propagation [30].

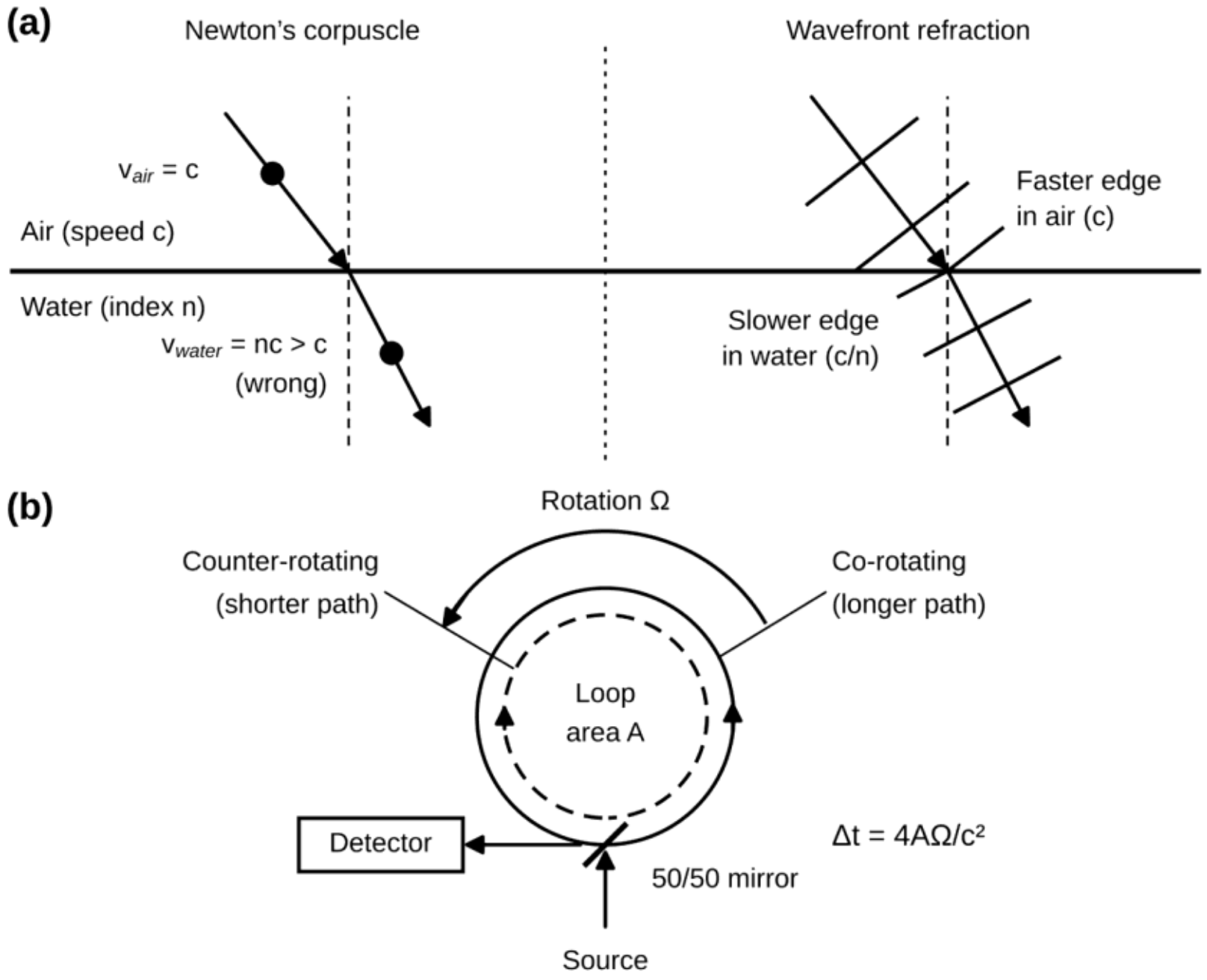

**Figure 8. Wave propagation benchmarks.** *(a)* Left: Newton’s corpuscular model requires light particles to speed up to $nc$ in water to bend toward the normal. Right: A continuous wavefront bends toward the normal because the edge entering water slows down to $c/n$. *(b)* The Sagnac interferometer: two counter-propagating waves around a rotating loop of area $A$ experience opposite path changes, returning with an arrival time lag $\Delta t = 4A\Omega/c^2$.

- **Intensity fluctuations.** Thermal light, such as the glow from a heated filament or a star, comes from a large number of independent atoms radiating with random phases. As these waves overlap, random constructive interference creates sudden bright spikes (irregular bursts of high energy) while destructive interference creates dark troughs. Averaging the squared intensity $\langle I^2 \rangle$ over many short time slices magnifies these spikes compared to squaring the mean intensity $\langle I \rangle^2$, yielding, for light from many independent emitters in a single mode, $g^{(2)}(0) = \langle I^2 \rangle / \langle I \rangle^2 = 2$ [31] (see Appendix A.2(4)), where the intensity variance is $\sigma_I^2 = \langle I^2 \rangle - \langle I \rangle^2$.

- **Fizeau drag.** If light were Newtonian corpuscles moving at $c/n$ inside water flowing at speed $v$, simple Galilean velocity addition would carry the particles along completely at speed $c/n + v$ (drag coefficient $1$). Instead, combining the wave’s phase velocity $c/n$ with the water's velocity $v$ via relativistic velocity addition gives $u \approx c/n + v(1 - 1/n^2)$. For water, $n = 1.33$ and $1 - 1/n^2 = 0.435$, in agreement with Fizeau's 1851 experiment [32] (whose data yields roughly $0.49$) and the more precise $0.434 \pm 0.02$ of Michelson and Morley in 1886 [33].

- **The Sagnac effect.** When a beam of light is split into two waves sent in opposite directions (one clockwise, one counter-clockwise; see Fig. 8b) around a closed loop of area $A$, both waves travel equal distances and recombine in phase if the loop is at rest. However, if the loop rotates with angular velocity $\Omega$, the detector moves away from the wave travelling *with* the rotation (forcing it to cover a longer path with relative speed $(c - v)$) and moves toward the wave travelling *against* the rotation (shortening its path with relative speed $(c + v)$). The two waves return with an arrival time difference $\Delta t = t_+ - t_- = 2\pi R \left(\frac{1}{c-v} - \frac{1}{c+v}\right) = \frac{4\pi R v}{c^2 - v^2} = \frac{4A\Omega}{c^2}$, since $v \ll c$, $v = \Omega R$ and area $A = \pi R^2$, producing a measurable shift in their interference fringe pattern [34]. Since, wave interference is extraordinarily sensitive to sub-wavelength path changes, modern ring-laser gyroscopes use this purely wave-interference shift to measure the Earth’s rotation and guide commercial airliners and spacecraft without moving mechanical parts. Unlike traditional gyroscopes, which rely on a rapidly spinning physical flywheel mounted on gimbals that suffer from friction, wear, and mechanical lag, a ring-laser gyroscope has zero spinning hardware inside, relying solely on continuous light waves circulating in a sealed cavity. Ring-laser gyroscopes thus rely on the interference of counter-propagating extended waves.

- **Aberration.** Stellar aberration is an apparent seasonal shift in the observed position of distant stars caused by the Earth’s orbital motion around the Sun; much like how vertically falling raindrops appear to slant diagonally toward a runner moving forward. Because the Earth moves sideways at $v \approx 29.8$ km/s across the incoming starlight, a telescope must be tilted slightly forward by an angle $v/c = 29.8 \text{ km/s}/c = 9.9 \times 10^{-5}$ rad (about $20.5''$) [35] so the light passes straight down the barrel. *If light were Newton's corpuscles,* then they would speed up to $nc$ upon entering the water-filled tube. Because they travel faster down the barrel, the telescope would need a smaller tilt angle ($\theta \approx v/(nc)$) to keep the starlight centred. *If light is a wave*, then aberration is caused by the tilt of the incoming planar wavefronts in the Earth's moving frame (and inside the water, the partial Fizeau drag $v(1 - 1/n^2)$ shifts the wave just enough to compensate for its slower speed $c/n$). Thus, wave theory predicts the exact same $20.5''$ angle whether the tube holds air or water. While Bradley originally visualized corpuscles falling into a moving tube, wave theory accounts for the exact same $20.5''$ displacement through the tilt of incoming planar wavefronts in the moving frame, and subsequent observations with water-filled telescopes [36] confirmed that wave propagation, rather than Newtonian corpuscular speed, governs the effect.

## 8.2 Experiments Often Cited as Proof of Light Quanta

Antibunching and beam-splitter anticorrelation are often read as showing that a "photon particle" cannot be split in half at a mirror. In a typical setup, researchers isolate a single atom (such as a calcium atom or a trapped ion) and excite it with a laser pulse so it emits strictly one quantum of energy at a time. When this emitted light hits a 50/50 half-silvered mirror (a beam splitter), half the wave is directed toward Detector A and the other half toward Detector B, while an electronic timer checks whether both detectors ever click simultaneously. When a weak classical wave (such as attenuated laser light, which is a coherent state with $g^{(2)}(0) = 1$) enters the beam splitter, the wave splits evenly, and the two detectors, each responding to the intensity at its port, occasionally click together by chance. When the light comes from a single isolated atom, Detector A and Detector B almost never click simultaneously: either A clicks or B clicks, and the detections are spaced out in time ("anti-bunched"). Thermal light, in which many atoms radiate independently with random phases, is even more bunched, with $g^{(2)}(0) = 2$ (Appendix A.2(4)). By isolating a single atom, researchers test a single elementary emission event.

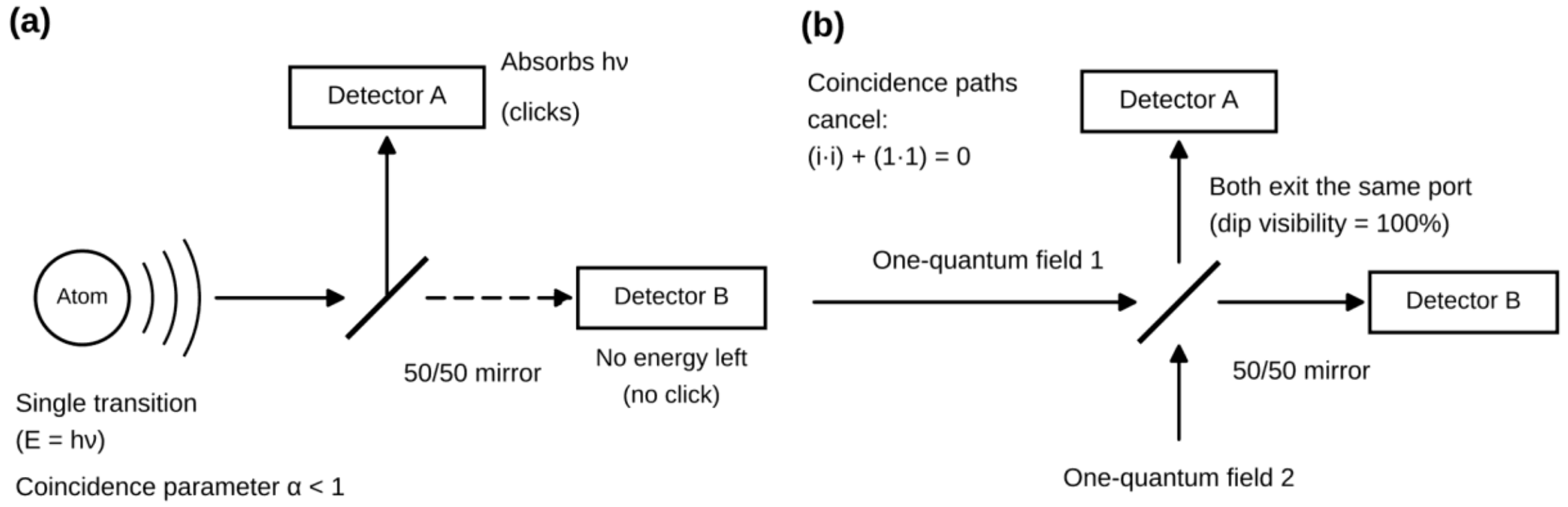

**Figure 9. Beam-splitter correlation experiments.** *(a)* Anticorrelation at a 50/50 mirror: a single atomic transition launches an extended one-quantum field of energy $h\nu$; once an atom in Detector A absorbs $h\nu$, no energy remains to trigger Detector B ($\alpha < 1$). *(b)* Hong–Ou–Mandel interference: when two indistinguishable one-quantum fields overlap at a 50/50 mirror, the two coincidence amplitudes (both reflecting, $i \times i = -1$, and both transmitting, $1 \times 1 = +1$) cancel destructively. The split-port amplitude is zero ($-1 + 1 = 0$), and the two quanta must still be delivered, so both leave together by one output port, with equal probability for either port (Appendix A.5).

A single isolated atom emits one unit of energy $h\nu$ and cannot emit another until it is re-excited. Its field is therefore not a classical wave of arbitrary amplitude (for which $\alpha \geq 1$ and $g^{(2)}(0) \geq 1$ see Appendix A.2(2, 3)), and it is not a localized bullet either: it is an extended field mode whose total energy is one indivisible unit $h\nu$, spread over the whole wavefront. The quoted radial thickness is an approximate characteristic length of the emitted extended wave, rather than a sharply bounded shell; its amplitude varies across space and time. We call this field a one-quantum field. It is not a localized bump, and it is not a classical wave train: its temporal extent is set by the emitter's lifetime $\tau$ (Section 3.5). For $\tau \approx 10ns$ the length along the direction of travel is $c\tau = 3 \times 10^{8}m/s \times 10^{-8}s \approx 3m$, so the one-quantum field is a thick spherical shell a few metres in radial thickness, spread over the entire wavefront. Its spectrum is the narrow line of width about $1/(2\pi\tau)$ around $\nu = (E_2 - E_1)/h$, not a single sharp frequency. It carries one unit of energy, spread over that whole extent, and it has no definite classical amplitude or phase, which is why its statistics are non-classical. At a beam splitter the mode divides into two output modes, but its single unit can be given to matter only once. When one detector atom absorbs it, the whole mode is emptied and the second detector cannot respond. We state plainly what this requires. The energy bookkeeping of an extended single-quantum mode is global, and this goes beyond classical Maxwell dynamics, which would let both ports respond in proportion to their intensities. The update is of the same kind as for any extended single excitation: one vibrational quantum of a drumhead can be absorbed at only one place on it. No signal passes between the detectors, and the counts of each detector alone are unchanged; only the joint record shows the effect. The measured $\alpha < 1$ therefore shows that the field of a single atom is a quantized extended mode, not that light is a particle. A natural objection is that a one-quantum field from a distant source, such as a hypothetical single transition on the Sun, is spread over a sphere of area about $10^{23}\ \mathrm{m}^2$, so it seems impossible for a single atom to absorb the entire unit of energy $h\nu$. In this reading, the probability that any particular atom absorbs is proportional to the local intensity and is extremely small. The total probability, summed over all possible absorption outcomes and including the possibility of escape or non-absorption, is normalized to one. Which atom absorbs is a matter of probability. If one atom absorbs the quantum, no further absorption of that same quantum is possible. This is a statement about the state of the whole field, not a signal travelling between atoms, and no classical mechanism for it exists.

Formally, these non-classical signatures are quantified using the second-order intensity correlation function, $g^{(2)}(0) = \langle I^2 \rangle / \langle I \rangle^2$ (see Appendix A.2(1)). For any classical wave ensemble, however weak, $\langle I^2 \rangle \geq \langle I \rangle^2$ (see Appendix A.2(2)), which enforces the classical bound $g^{(2)}(0) \geq 1$. (Note: For a quantum field, the corresponding photodetection correlation is expressed using normally ordered field operators; for a single mode, it is $g^{(2)}(0) = \langle \hat{a}^\dagger \hat{a}^\dagger \hat{a} \hat{a} \rangle / \langle \hat{a}^\dagger \hat{a} \rangle^2$. The intensity expression used here is for the classical-wave comparison).

Five classic benchmarks are routinely cited as evidence for light particles. Each rules out a classical wave, but none requires a localized particle: each is accounted for by the one-quantum content of an extended mode together with the quantized response of the detecting atoms:

- **Antibunching [37].** In resonance fluorescence from a single atom, detection counts yield $g^{(2)}(0) < 1$ because detections avoid arriving together. Rather than requiring a light particle, this spacing reflects the emitting atom's recovery time between transitions, equivalently the one-quantum content of its emitted field.

- **Anticorrelation at a beam splitter [38].** When heralded light from a single atomic cascade is directed onto a half-silvered mirror, the conditioned coincidence parameter drops far below the classical wave limit ($\alpha = \langle I_A I_B \rangle_G / (\langle I_A \rangle_G \langle I_B \rangle_G) \geq 1$) to a measured value of $\alpha = 0.18 \pm 0.06$ (see Fig. 9a, Appendix A.2(3)). The single-quantum mode divides over both ports; once one detector atom absorbs $h\nu$, the mode is emptied (the global bookkeeping stated above) and the second port cannot respond. (Note: In quantum optics, *heralded* means that the arrival of one emitted quantum is used as a trigger (or "herald") to announce that a second, twin quantum has just been created and is on its way.)

- **Two-quantum interference at a beam splitter (Hong–Ou–Mandel) [39]**. The 1987 experiment used a pair of photons from parametric down-conversion; the version with two independent single-atom emitters was done later with trapped atoms and ions [40, 41]. Two one-quantum fields, one entering each input port of a 50/50 beam splitter, are given a controllable relative delay in arrival time. A coincidence means that one detector in each output port registers a quantum in the same detection window. When the delay is large, the two fields do not overlap in time, they do not interfere, and coincidences are frequent (rate $C_{max}$). When the delay is zero, so that the two fields overlap completely in time and are otherwise indistinguishable, the coincidence rate drops sharply (rate $C_{min}$) and both quanta leave by the same output port (Appendix A.5). The depth of this dip is the visibility $V = (C_{max} - C_{min})/C_{max}$. V = 0% means no dip (as for one red and one blue wave, which cannot interfere), and V = 100% means that at zero delay the two output detectors never click together. Two classical waves of equal intensity with random relative phase give at most 50% (Appendix A.4), because averaging $\cos^2\Delta\varphi$ over the random phase leaves a baseline of 1/2 that cannot be cancelled. The measured visibility exceeds 50% because the two alternatives "both reflected" ($i \times i = -1$) and "both transmitted" ($1 \times 1 = +1$) are alternatives of a two-quantum state of two extended modes, and for indistinguishable fields their amplitudes cancel (Appendix A.5). This cancellation is an interference of two-quantum alternatives in the joint description of the two modes, not an interference of two three-dimensional wave amplitudes, which is why classical waves cannot reach it. It is an interference of extended modes, not a collision of localized pellets. The result concerns indistinguishable excitations of extended field modes; it does not establish localized trajectories for the individual excitations.

- **Compton coincidences [20]**. In the Bothe–Geiger experiment the recoil electron and the scattered X-rays are detected together, event by event, within the resolving time of the counters. This excluded statistical-only theories such as the BKS proposal (Bohr, Kramers and Slater, 1924), in which the emission of the scattered wave and the recoil of the electron occur independently and energy and momentum are conserved only on average. A classical wave acting on an electron cannot be correlated event by event with one recoil direction; what is needed is a joint electron–field state, in which the scattered field and the recoil belong to a single event and share the available energy $h\nu - h\nu'$ and momentum. In the present interpretation, this is described by a quantized extended field whose single unit is exchanged once, without requiring a localized particle: nothing in the coincidence record assigns a trajectory to the scattered unit before it is detected.

- **Einstein’s fluctuation formula [42]**. The energy fluctuations in a thermal cavity contain two distinct terms, $\langle \Delta E^2 \rangle = \left( h\nu\rho + \frac{c^3 \rho^2}{8\pi\nu^2} \right) V d\nu$, where $\rho$ is the spectral energy density (see Appendix A.6 for derivation). The second term arises naturally from random beats and interference among overlapping classical waves inside the hot cavity, producing energy fluctuations proportional to $\rho^2$. The first term, proportional to $\rho$, is the shot-noise-like term; Einstein [42] read it as particle-like. It shows that the energy of the radiation in a sub-volume changes in units of $h\nu$. That is a property of the discrete energy content of the field modes (as in Appendix A.5), and it is present for radiation without walls, such as the cosmic microwave background. It requires discrete energy content, not localization: the same term arises for a quantized extended mode. The second term, proportional to $\rho^2$, is the wave-interference term.

## 8.3 One extended field, quantized exchanges

Taken together, these experiments do not require light to be a localized particle at any stage. Light is born as an extended field and stays extended until a confined absorber takes its energy in one unit. "Wave–particle duality" confuses two things: the extended propagation of the field, and the indivisible unit in which confined matter exchanges energy with it. The field is not always a classical wave: a single atom produces a field with exactly one unit $h\nu$, and this field has non-classical statistics. Just as a violin string or a crystal lattice holds vibrational energy only in discrete standing-wave steps fixed by its boundaries, a confined electron holds energy only in discrete patterns, and when an atom changes level, it launches an extended field whose total energy is bounded by that atomic step, $h\nu$. This reading is consistent with every experiment examined, without assigning a position or trajectory to the unit before detection. Asking "which path did the unit take?" has no answer in this picture; the picture says only that at absorption the whole unit is delivered at one place:

- **Double-slit interference.** The one-quantum field of a single transition is spread across its entire wavefront. It passes through both slits simultaneously to form the interference fringes, yet it is registered at only one point on the screen, where a single confined detector atom absorbs the one unit $h\nu$.

- **Anticorrelation at a beam splitter.** The single-quantum mode divides over both output ports, but its one unit $h\nu$ can be absorbed only once. Once one detector atom absorbs it, the mode is emptied and the second port cannot respond (global bookkeeping, Section 8.2), yielding $\alpha < 1$ alongside the source's recovery-time antibunching $g^{(2)}(0) < 1$.

- **Classical wave limit.** A strong, steady beam is the overlapping superposition of waves from countless independent atomic transitions, smoothing out individual emission dead times into a continuous, fluctuating classical intensity. This is why the macroscopic and averaged effects of Sections 4 to 6 (transition rates, Doppler-like frequency shifts, and spectra) require no particle model at all.

- **Entangled pairs.** In Bell tests with photon pairs [43–45] the two members of a pair show correlations that no local hidden-variable account can reproduce. The present reading does not claim otherwise. Its claim concerns what propagates: an extended field, not a localized corpuscle. For a pair, the entangled state is one joint state of two extended modes, and the correlations belong to that joint state, not to any signal passing between the stations; each station alone sees only random outcomes. The wave picture therefore removes the corpuscle from the account of light; it does not restore local realism, which the experiments themselves exclude.

In short, every light-matter experiment separates cleanly into three stages: (1) emission, where a confined atom undergoes a discrete transition and launches a one-quantum field of total energy $h\nu$; (2) propagation, where that field travels and interferes as an extended wave, spread over its whole wavefront; and (3) detection, where another confined atom absorbs the available energy $h\nu$ in a single localized jump. At no stage does light become a localized pellet. Planck's constant $h$ enters every interaction through the confined matter that generates and detects the field (Sections 3 to 7) and, for single-atom sources, through the one-quantum content of the field's mode (Section 8). When a single isolated atom radiates, its recovery time and its one-quantum energy give the field its non-classical statistics. When many atoms radiate together, the individual time gaps wash out and the field approaches the continuous wave of classical optics, with $g^{(2)}(0) \rightarrow 1$ for a steady laser-like beam and $g^{(2)}(0) = 2$ for thermal light (Section 8.4).

What is claimed and what is not. Claimed: (i) a classical field acting on quantized matter is enough for the photoelectric effect, the mean Compton shift and, in Planck's model, the blackbody spectrum; (ii) the field of a single atom is an extended one-quantum field and not a localized particle; (iii) the countable steps in every experiment examined belong to confined matter or, for single-atom sources, to the one-quantum content of the field. Not claimed: that light is always a classical wave; that the emptying of the field by one absorber has a mechanism beyond the standard quantum rules; that local hidden variables are restored (Bell tests exclude them); or that this reading makes predictions different from standard quantum optics. It is an interpretation, not a rival theory.

## 8.4 How to check this reading

Grounding the quantum step in confined matter gives clear, checkable statements about any light source; standard quantum optics satisfies them too:

- Consider $n$ independent emitters, each of which has emitted exactly one quantum $h\nu$ into the detected mode within the detection window. The field then contains exactly $n$ quanta and $g^{(2)}(0) = 1 - 1/n$: zero for $n = 1$, one half for $n = 2$, approaching 1 for large $n$. If instead the emitters are driven incoherently and their fields add with random phases (thermal light, for example a filament or the Sun), the number of quanta in the mode fluctuates and $g^{(2)}(0) = 2 - 1/N \rightarrow 2$ (Appendix A.2(4)), where N is the number of independent random-phase emitters of Appendix A.2(4), not the n above. The measured value therefore tells which kind of source is present.

- Any source with $g^{(2)}(0) < 1$ rules out an unquantized classical wave, because classical intensities satisfy $\langle I^2 \rangle \geq \langle I \rangle^2$ (Appendix A.2(2)). This holds whatever the interpretation.

- Interference fringes persist with unchanged visibility when the emission rate is reduced so that only a single quantum is in the apparatus at a time. These conditions are also satisfied by standard quantum optics; they are consistency conditions, not discriminating predictions. What distinguishes the present reading is what it does not assign: any position or trajectory for the unit $h\nu$ before detection. None of the experiments discussed here has shown such a trajectory. Weak-measurement experiments have reconstructed average photon trajectories in a two-slit interferometer [46]; these are ensemble averages over many detections and do not assign a trajectory to an individual unit.

# 9 Conclusion

An accelerated charge makes a kink in its field lines, and the kink travels outward as a thin shell at the speed c. This is light. From the geometry follow the $1/r$ radiation field, the $sin\theta$ pattern and Larmor’s formula, and the electric and magnetic parts of the pulse rise and fall together (Section 2).

A bound charge is a standing pattern. It holds only certain energies, it radiates only when its pattern changes, and the light it emits is a classical wave at the beat frequency of two of its levels. The Franck–Hertz experiment shows these steps with no light involved (Section 3).

The photoelectric effect, Compton scattering and blackbody radiation then follow from a classical wave acting on quantized matter. In the photoelectric effect, the electron’s own frequencies are in resonance with the light, and the threshold, the energy $h\nu - W$ and the absence of delay all follow (Section 4). In Compton scattering, the electron’s wave, the incident wave and the scattered wave match in phase, which gives the shift of Eq. (5.1) with no intensity in it (Section 5). In Planck's treatment of blackbody radiation, the modes of the cavity are classical waves and the steps of size $h\nu$ belong to the walls (Section 6). The same steps appear in matter alone: in the heat capacity of a solid, in the flux of a superconducting ring and in a cooled gas (Section 7). In all of these, the quantization lives in the matter, and a classical wave suffices for the light.

In single-atom correlation tests the field is not a classical wave: antibunching and beam-splitter anticorrelation show that the field of a single atom carries exactly one indivisible unit of energy $h\nu$, and Hong–Ou–Mandel interference shows interference between two such fields. These experiments do not require light to be localized. Interference, Fizeau drag and the Sagnac effect trace its extended wavefront, and the single unit is spread over that whole wavefront until one confined absorber takes it. Light is born as an extended field and stays extended until it ends; the countable steps belong to the confined matter at both ends of the exchange and, for single-atom sources, to the one-quantum content of the field.

**9.1 What can be checked.** For $n$ independent emitters that each contribute exactly one quantum to the detected mode, $g^{(2)}(0) = 1 - 1/n$; for thermal light $g^{(2)}(0) = 2 - 1/N$ (see Appendix A.2(4)). Any source with $g^{(2)}(0) < 1$ excludes a classical wave. The phase-matching conditions of Eq. (5.2) give a Compton shift that is independent of intensity, and Eq. (4.1) gives a photoelectric $K_{max}$ that depends on frequency alone. Each of these is directly testable, and each is consistent with standard quantum optics. The practical conclusion is that "wave–particle duality" merges two things: the extended propagation of the field, and the indivisible unit in which confined matter exchanges energy with it. Rather than asking "is light a wave or a particle?", the right question is "what is exchanging the energy, and how?". In every phenomenon from blackbody cavities to single-atom beam splitters the answer is confined, quantized matter, together with, for single-atom sources, the one-quantum content of the field, while light is the extended field, classical in bulk and a one-quantum field for a single atom, that links the two. Finally, as noted in Section 9.2, this perspective extends to single-electron diffraction, the Fourier origin of the uncertainty principle and the directionality of laser light.

This article offers an alternative reading of established experiments, not a new theory or a new prediction. Its value is in showing, case by case, where the quantum step enters, so that readers can judge the reading for themselves.

## 9.2 Concluding Note: Electron Diffraction, Uncertainty, and Laser Directionality

Three related questions naturally arise from this wave-centred view of light and matter:

- **Single-electron diffraction and double-slit interference.** When electrons pass one by one through a crystal or a double slit, they build up an interference pattern just like light [47]. Rather than contradicting our thesis, *this shows that matter, too, propagates as an extended wave and is registered at one place by a localized detection event*. Bound electrons have discrete energies because of spatial confinement (Section 3); a free electron in a beam does not, and its arrival is still a single localized event, exactly as for the one-quantum light field of Section 8.

- **Heisenberg’s uncertainty principle.** Textbooks often introduce $\Delta x \, \Delta p \geq \hbar/2$ [48] using "Heisenberg’s microscope," picturing a photon bullet kicking an electron. In reality, this inequality is a universal property of *all* waves (see digression below): a wave packet localized within a narrow spatial width $\Delta x$ necessarily requires a broad spread of wavenumbers $\Delta k \geq 1/(2\Delta x)$ by Fourier analysis. Multiplying by $\hbar$ via de Broglie’s matter-wave relation ($p = \hbar k$) yields $\Delta x \, \Delta p \geq \hbar/2$ directly from wave mechanics, with no light particles required. This statement concerns wave packets in general, of matter or of light. It applies equally to the one-quantum field of Section 8, but that field is long, with length $c\tau$ set by the emitter's lifetime $\tau$, and not a narrow packet.

**Digression:** A single pure sine wave stretches infinitely across all space, so to build a localized bump (a wave packet) of width $\Delta x$, you must add together a wide range of different wavelengths so they interfere constructively inside the bump and cancel out everywhere else. Now, consider a Gaussian wave packet centred at $x = 0$ with spatial width parameter $\sigma_x$: $\psi(x) = A e^{-x^2/(4\sigma_x^2)}$, where $A$ is the normalization constant for this wave packet (so that $\int |\psi(x)|^2 dx = 1$). In quantum mechanics, the probability density is $|\psi(x)|^2 = |A|^2 e^{-x^2/(2\sigma_x^2)}$. To find the recipe of wavenumbers $k$ needed to build this spatial bump, take the Fourier transform $\phi(k)$: $\phi(k) = \frac{1}{\sqrt{2\pi}} \int_{-\infty}^{\infty} \psi(x) e^{-ikx} \, dx = \frac{A}{\sqrt{2\pi}} \int_{-\infty}^{\infty} e^{-x^2/(4\sigma_x^2) - ikx} \, dx$. Completing the square in the exponent and evaluating the standard Gaussian integral ($\int_{-\infty}^{\infty} e^{-au^2} \, du = \sqrt{\frac{\pi}{a}}$) gives another Gaussian curve in $k$-space: $\phi(k) = A\sqrt{2}\sigma_x \, e^{-\sigma_x^2 k^2}$. The probability density in k-space is $|\varphi(k)|^2 \propto e^{(-2\sigma_x^2 k^2)}$. Match this exponent to the standard Gaussian probability formula $e^{-k^2/(2\Delta k^2)}$ gives $\frac{1}{2(\Delta k)^2} = 2\sigma_x^2 \Longrightarrow (\Delta k)^2 = \frac{1}{4\sigma_x^2}$. Since $\Delta x = \sigma_x$, by substituting we get $\Delta k = \frac{1}{2\Delta x} \Longrightarrow \Delta x \, \Delta k = \frac{1}{2}$. The Gaussian wave packet minimizes the product of the rms position and wavenumber uncertainties; other normalized wave packets have an equal or larger product and hence $\Delta x \, \Delta k \geq \frac{1}{2} \Longleftrightarrow \Delta k \geq \frac{1}{2\Delta x}$. Multiply both sides by $\hbar$ using de Broglie's momentum relation ($p = \hbar k \Longrightarrow \Delta p = \hbar \Delta k$): gives $\Delta x\,(\hbar \Delta k) \geq \frac{\hbar}{2} \Longrightarrow \mathbf{\Delta x\,\Delta p} \geq \frac{\hbar}{\mathbf{2}}$. *Key Takeaway:* Uncertainty is not caused by a photon "kicking" a particle, it is a built-in mathematical property of all waves.

- **Directionality of laser beams.** In Section 2, a single accelerated charge radiates an expanding spherical kink shell, whereas the experiments in Section 8 employ tightly collimated laser beams. A laser does not fire streams of aligned pellets; it is an optical cavity with parallel mirrors that forces a large number of excited atoms to oscillate in phase. The spherical wavefronts emitted by individual atoms interfere constructively along the cavity axis and destructively in all sideways directions, shaping the collective electromagnetic wave into a narrow, coherent beam [49].

## Appendix:

### (A.1) Derivation of superconducting energy gap, $\boldsymbol{2\Delta \approx 3.5 k_B T_c}$

Appendix A.1 is included for completeness, so that readers can follow the origin of the superconducting energy gap used in Section 7.2. It is not needed for the main argument and may be skipped. In a superconductor, electrons near the Fermi surface with opposite momenta and spins ($\mathbf{k}\uparrow$ and $-\mathbf{k}\downarrow$) experience a weak attractive interaction $-V$ mediated by lattice vibrations (phonons). The simplified BCS Hamiltonian: $H = \sum_{\mathbf{k},\sigma} \xi_{\mathbf{k}}\, c^\dagger_{\mathbf{k}\sigma} c_{\mathbf{k}\sigma} - V \sum_{\mathbf{k},\mathbf{k}'} c^\dagger_{\mathbf{k}\uparrow}\, c^\dagger_{-\mathbf{k}\downarrow} c_{-\mathbf{k}'\downarrow} c_{\mathbf{k}'\uparrow}$, **(Eq.1)** where $\xi_{\mathrm{k}}$ is the kinetic energy of an electron measured relative to the Fermi energy ($\epsilon_{\mathbf{k}} - E_F$), $c^\dagger, c$**:** are electron creation and annihilation operators respectively. The first Term ($c^\dagger_{\mathbf{k}\sigma} c_{\mathbf{k}\sigma}$): is the *number operator* ($\hat{n}_{\mathbf{k}\sigma}$). It counts whether an electronic state with momentum $\mathbf{k}$ and spin $\sigma$ is occupied (giving $1$) or empty (giving $0$). Multiplied by $\xi_{\mathbf{k}}$, it sums up the total kinetic energy of all individual electrons. Second Term ($c^\dagger_{\mathbf{k}\uparrow} c^\dagger_{-\mathbf{k}\downarrow} c_{-\mathbf{k}'\downarrow} c_{\mathbf{k}'\uparrow}$): Reading from right to left, $c_{-\mathbf{k}'\downarrow} c_{\mathbf{k}'\uparrow}$ destroys (annihilates) a pair of electrons with opposite momenta ($\mathbf{k}', -\mathbf{k}'$) and opposite spins ($\uparrow, \downarrow$). Then, $c^\dagger_{\mathbf{k}\uparrow} c^\dagger_{-\mathbf{k}\downarrow}$ immediately creates a new pair in a different momentum state ($\mathbf{k}, -\mathbf{k}$). Physically, this represents two electrons scattering off a lattice vibration (phonon) from one paired state into another. In the superconducting state, all Cooper pairs condense into a single coherent wave function. Because the fluctuations around the average pairing state are tiny, we apply a mean-field approximation by defining the *energy gap parameter* $\Delta$: $\Delta = V \sum_{\mathbf{k}'} \langle c_{-\mathbf{k}'\downarrow} c_{\mathbf{k}'\uparrow} \rangle$ **(Eq. 2)**, where $\langle c_{-\mathbf{k}'\downarrow} c_{\mathbf{k}'\uparrow} \rangle$ is non-zero and measures the quantum mechanical probability amplitude that a Cooper pair exists in state $\mathbf{k}'$ and is coherent with the rest of the condensate. Substituting this average field into the Hamiltonian reduces the complex four-operator interaction into a quadratic mean-field Hamiltonian: $H_{\mathrm{MF}} = \sum_{\mathbf{k},\sigma} \xi_{\mathbf{k}}\, c^\dagger_{\mathbf{k}\sigma} c_{\mathbf{k}\sigma} - \sum_{\mathbf{k}} \left( \Delta c^\dagger_{\mathbf{k}\uparrow} c^\dagger_{-\mathbf{k}\downarrow} + \Delta^* c_{-\mathbf{k}\downarrow} c_{\mathbf{k}\uparrow} \right) + \frac{|\Delta|^2}{V}$. The additional term $\frac{|\Delta|^2}{V}$ comes from *mean-field decoupling*, which avoids double-counting interaction energy when simplifying four operators down to two. To show this, let $\hat{A} = c^\dagger_{\mathbf{k}\uparrow} c^\dagger_{-\mathbf{k}\downarrow}$ and $\hat{B} = c_{-\mathbf{k}'\downarrow} c_{\mathbf{k}'\uparrow}$. We write each operator as its average value plus a tiny quantum fluctuation ($\delta A = \hat{A} - \langle \hat{A} \rangle$): $\hat{A}\hat{B} =$

$(\langle\hat{A}\rangle + \delta A)(\langle\hat{B}\rangle + \delta B) = \langle\hat{A}\rangle\langle\hat{B}\rangle + \langle\hat{A}\rangle\delta B + \delta A\langle\hat{B}\rangle + \delta A\delta B$. Assuming the fluctuations are tiny, we drop the second-order term ($\delta A\delta B \approx 0$). Replacing $\delta A = \hat{A} - \langle\hat{A}\rangle$ and $\delta B = \hat{B} - \langle\hat{B}\rangle$ gives: $\hat{A}\hat{B} \approx \langle\hat{A}\rangle\hat{B} + \hat{A}\langle\hat{B}\rangle - \langle\hat{A}\rangle\langle\hat{B}\rangle$. Now multiply this by the interaction strength $-V$ and sum over $\mathbf{k}$ and $\mathbf{k}'$. Using the definitions $\Delta = V\sum_{\mathbf{k}'}\langle\hat{B}\rangle$ and $\Delta^* = V\sum_{\mathbf{k}}\langle\hat{A}\rangle$, the last term becomes: $-V\sum_{\mathbf{k},\mathbf{k}'}(-\langle\hat{A}\rangle\langle\hat{B}\rangle) = +V\left(\frac{\Delta^*}{V}\right)\left(\frac{\Delta}{V}\right) = +\frac{|\Delta|^2}{V}$. To solve $H_{\text{MF}}$, we switch from bare electron operators ($c$) to new "quasiparticle" operators ($\gamma$) that represent broken-pair excitations: $c_{\mathbf{k}\uparrow} = u_{\mathbf{k}}\gamma_{\mathbf{k}\uparrow} + v_{\mathbf{k}}\gamma_{-\mathbf{k}\downarrow}^{\dagger}$; $c_{-\mathbf{k}\downarrow}^{\dagger} = -v_{\mathbf{k}}^*\gamma_{\mathbf{k}\uparrow} + u_{\mathbf{k}}^*\gamma_{-\mathbf{k}\downarrow}^{\dagger}$; where $|v_{\mathbf{k}}|^2$ is the probability that the pair state $(\mathbf{k}\uparrow, -\mathbf{k}\downarrow)$ is *occupied* by a Cooper pair and $|u_{\mathbf{k}}|^2$ is the probability that the pair state $(\mathbf{k}\uparrow, -\mathbf{k}\downarrow)$ is *empty* (unoccupied). Because a state must either be occupied or empty and to preserve fermion anti-commutation rules, the coherence factors $u_k$ and $v_k$ must satisfy $|u_k|^2 + |v_k|^2 = 1$. Expanding the Kinetic Energy Term ($\xi_{\mathbf{k}}$): Plug the operators (the four Bogoliubov transformation equations) into the first bracket of $H_{\mathbf{k}}$ (of Eq. 1) and expand the products to get *spin-up number operator*: $c_{\mathbf{k}\uparrow}^{\dagger}c_{\mathbf{k}\uparrow} = (u_{\mathbf{k}}\gamma_{\mathbf{k}\uparrow}^{\dagger} + v_{\mathbf{k}}\gamma_{-\mathbf{k}\downarrow})(u_{\mathbf{k}}\gamma_{\mathbf{k}\uparrow} + v_{\mathbf{k}}\gamma_{-\mathbf{k}\downarrow}^{\dagger}) = u_{\mathbf{k}}^2\gamma_{\mathbf{k}\uparrow}^{\dagger}\gamma_{\mathbf{k}\uparrow} + v_{\mathbf{k}}^2\gamma_{-\mathbf{k}\downarrow}\gamma_{-\mathbf{k}\downarrow}^{\dagger} + \mathbf{u_k v_k}(\boldsymbol{\gamma}_{\mathbf{k}\uparrow}^{\dagger}\boldsymbol{\gamma}_{-\mathbf{k}\downarrow}^{\dagger} + \boldsymbol{\gamma}_{-\mathbf{k}\downarrow}\boldsymbol{\gamma}_{\mathbf{k}\uparrow})$, and *spin-down number operator*: $c_{-\mathbf{k}\downarrow}^{\dagger}c_{-\mathbf{k}\downarrow} = (-v_{\mathbf{k}}\gamma_{\mathbf{k}\uparrow} + u_{\mathbf{k}}\gamma_{-\mathbf{k}\downarrow}^{\dagger})(-v_{\mathbf{k}}\gamma_{\mathbf{k}\uparrow}^{\dagger} + u_{\mathbf{k}}\gamma_{-\mathbf{k}\downarrow}) = v_{\mathbf{k}}^2\gamma_{\mathbf{k}\uparrow}\gamma_{\mathbf{k}\uparrow}^{\dagger} + u_{\mathbf{k}}^2\gamma_{-\mathbf{k}\downarrow}^{\dagger}\gamma_{-\mathbf{k}\downarrow} - u_{\mathbf{k}}v_{\mathbf{k}}(\gamma_{\mathbf{k}\uparrow}\gamma_{-\mathbf{k}\downarrow} + \gamma_{-\mathbf{k}\downarrow}^{\dagger}\gamma_{\mathbf{k}\uparrow}^{\dagger})$. Notice the anticommutation rules for fermions: $\gamma_{\mathbf{k}\uparrow}\gamma_{-\mathbf{k}\downarrow} = -\gamma_{-\mathbf{k}\downarrow}\gamma_{\mathbf{k}\uparrow}$ and $\gamma_{-\mathbf{k}\downarrow}^{\dagger}\gamma_{\mathbf{k}\uparrow}^{\dagger} = -\gamma_{\mathbf{k}\uparrow}^{\dagger}\gamma_{-\mathbf{k}\downarrow}^{\dagger}$. Applying these minus signs flips the sign of the second expression so both add together constructively: $\text{Off-diagonal kinetic part} = \mathbf{2}\boldsymbol{\xi}_{\mathbf{k}}\mathbf{u_k v_k}(\boldsymbol{\gamma}_{\mathbf{k}\uparrow}^{\dagger}\boldsymbol{\gamma}_{-\mathbf{k}\downarrow}^{\dagger} + \boldsymbol{\gamma}_{-\mathbf{k}\downarrow}\boldsymbol{\gamma}_{\mathbf{k}\uparrow})$. Now Expanding the Pairing Term (-$\Delta$) (the second term): plug the operators into the second bracket of $H_{\mathbf{k}}$ (of Eq.1): one gets *pair creation term*: $c_{\mathbf{k}\uparrow}^{\dagger}c_{-\mathbf{k}\downarrow}^{\dagger} = (u_{\mathbf{k}}\gamma_{\mathbf{k}\uparrow}^{\dagger} + v_{\mathbf{k}}\gamma_{-\mathbf{k}\downarrow})(-v_{\mathbf{k}}\gamma_{\mathbf{k}\uparrow} + u_{\mathbf{k}}\gamma_{-\mathbf{k}\downarrow}^{\dagger}) = -u_{\mathbf{k}}v_{\mathbf{k}}\gamma_{\mathbf{k}\uparrow}^{\dagger}\gamma_{\mathbf{k}\uparrow} + u_{\mathbf{k}}v_{\mathbf{k}}\gamma_{-\mathbf{k}\downarrow}\gamma_{-\mathbf{k}\downarrow}^{\dagger} + \mathbf{u}_{\mathbf{k}}^{\mathbf{2}}\boldsymbol{\gamma}_{\mathbf{k}\uparrow}^{\dagger}\boldsymbol{\gamma}_{-\mathbf{k}\downarrow}^{\dagger} - \mathbf{v}_{\mathbf{k}}^{\mathbf{2}}\boldsymbol{\gamma}_{-\mathbf{k}\downarrow}\boldsymbol{\gamma}_{\mathbf{k}\uparrow}$. And the *pair annihilation term*: $c_{-\mathbf{k}\downarrow}c_{\mathbf{k}\uparrow} = (-v_{\mathbf{k}}\gamma_{\mathbf{k}\uparrow}^{\dagger} + u_{\mathbf{k}}\gamma_{-\mathbf{k}\downarrow})(u_{\mathbf{k}}\gamma_{\mathbf{k}\uparrow} + v_{\mathbf{k}}\gamma_{-\mathbf{k}\downarrow}^{\dagger}) = -u_{\mathbf{k}}v_{\mathbf{k}}\gamma_{\mathbf{k}\uparrow}^{\dagger}\gamma_{\mathbf{k}\uparrow} + u_{\mathbf{k}}v_{\mathbf{k}}\gamma_{-\mathbf{k}\downarrow}\gamma_{-\mathbf{k}\downarrow}^{\dagger} - \mathbf{v}_{\mathbf{k}}^{\mathbf{2}}\boldsymbol{\gamma}_{\mathbf{k}\uparrow}^{\dagger}\boldsymbol{\gamma}_{-\mathbf{k}\downarrow}^{\dagger} + \mathbf{u}_{\mathbf{k}}^{\mathbf{2}}\boldsymbol{\gamma}_{-\mathbf{k}\downarrow}\boldsymbol{\gamma}_{\mathbf{k}\uparrow}$. Adding these two expressions together and multiplying by $-\Delta$ gives the off-diagonal pairing contribution: $\text{Off-diagonal pairing part} = -\boldsymbol{\Delta}(\mathbf{u}_{\mathbf{k}}^{\mathbf{2}} - \mathbf{v}_{\mathbf{k}}^{\mathbf{2}})(\boldsymbol{\gamma}_{\mathbf{k}\uparrow}^{\dagger}\boldsymbol{\gamma}_{-\mathbf{k}\downarrow}^{\dagger} + \boldsymbol{\gamma}_{-\mathbf{k}\downarrow}\boldsymbol{\gamma}_{\mathbf{k}\uparrow})$. Now combining Both Contributions (Combine the off-diagonal terms) by factoring out the common operator pair $(\gamma_{\mathbf{k}\uparrow}^{\dagger}\gamma_{-\mathbf{k}\downarrow}^{\dagger} + \gamma_{-\mathbf{k}\downarrow}\gamma_{\mathbf{k}\uparrow})$: $H_{\text{off-diagonal}} = [\mathbf{2}\boldsymbol{\xi}_{\mathbf{k}}\mathbf{u_k v_k} - \boldsymbol{\Delta}(\mathbf{u}_{\mathbf{k}}^{\mathbf{2}} - \mathbf{v}_{\mathbf{k}}^{\mathbf{2}})](\gamma_{\mathbf{k}\uparrow}^{\dagger}\gamma_{-\mathbf{k}\downarrow}^{\dagger} + \gamma_{-\mathbf{k}\downarrow}\gamma_{\mathbf{k}\uparrow})$. Collecting the coefficients of the off-diagonal terms ($\gamma_{\mathbf{k}\uparrow}^{\dagger}\gamma_{-\mathbf{k}\downarrow}^{\dagger}$ and $\gamma_{-\mathbf{k}\downarrow}\gamma_{\mathbf{k}\uparrow}$) gives: $\text{Off-diagonal coefficient} = 2\xi_{\mathbf{k}}u_{\mathbf{k}}v_{\mathbf{k}} - \Delta(u_{\mathbf{k}}^2 - v_{\mathbf{k}}^2)$. To make the Hamiltonian diagonal (so quasiparticles do not spontaneously appear or disappear), we force this off-diagonal coefficient to equal zero: $2\xi_{\mathbf{k}}u_{\mathbf{k}}v_{\mathbf{k}} = \Delta(u_{\mathbf{k}}^2 - v_{\mathbf{k}}^2)$. Since $u_{\mathbf{k}}^2 + v_{\mathbf{k}}^2 = 1$, we can parameterize them using a trigonometry angle $\theta_{\mathbf{k}}$: let $u_{\mathbf{k}} = \cos\theta_{\mathbf{k}}$ and $v_{\mathbf{k}} = \sin\theta_{\mathbf{k}}$. Substituting these in gives: $\xi_{\mathbf{k}}(2\sin\theta_{\mathbf{k}}\cos\theta_{\mathbf{k}}) = \Delta(\cos^2\theta_{\mathbf{k}} - \sin^2\theta_{\mathbf{k}}) \Longrightarrow \xi_{\mathbf{k}}\sin(2\theta_{\mathbf{k}}) = \Delta\cos(2\theta_{\mathbf{k}})$ Dividing through gives $\tan(2\theta_{\mathbf{k}}) = \frac{\Delta}{\xi_{\mathbf{k}}}$. Drawing a right triangle with opposite side $\Delta$ and adjacent side $\xi_{\mathbf{k}}$, the hypotenuse is naturally $E_{\mathbf{k}} = \sqrt{\xi_{\mathbf{k}}^2 + \Delta^2}$. From this right triangle, we read off the sine and cosine directly: $2u_{\mathbf{k}}v_{\mathbf{k}}$: $\sin(2\theta_{\mathbf{k}}) = \frac{\text{Opposite}}{\text{Hypotenuse}} = \frac{\Delta}{E_{\mathbf{k}}}$ and $\cos(2\theta_{\mathbf{k}})$: $\frac{\text{Adjacent}}{\text{Hypotenuse}} = \frac{\xi_{\mathbf{k}}}{E_{\mathbf{k}}}$. Using the half-angle identity $v_{\mathbf{k}}^2 = \sin^2\theta_{\mathbf{k}} = \frac{1}{2}(1 - \cos(2\theta_{\mathbf{k}}))$, we immediately get: $|v_{\mathbf{k}}|^2 = \frac{1}{2}\left(1 - \frac{\xi_{\mathbf{k}}}{E_{\mathbf{k}}}\right)$. Choosing them to eliminate all off-diagonal terms in $H_{\mathrm{MF}}$ yields: $2u_{\mathbf{k}}v_{\mathbf{k}} = \frac{\Delta}{E_{\mathbf{k}}},\ |v_{\mathbf{k}}|^2 = \frac{1}{2}\left(1 - \frac{\xi_{\mathbf{k}}}{E_{\mathbf{k}}}\right)$. Here, $E_{\mathbf{k}}$ is the energy required to create a single quasiparticle excitation$E_{\mathbf{k}} = \sqrt{\xi_{\mathbf{k}}^2 + |\Delta|^2}$. In terms of these quasiparticles, the Hamiltonian becomes completely diagonal: $H_{\mathrm{MF}} = E_{\mathrm{ground}} + \sum_{\mathbf{k},\sigma} E_{\mathbf{k}}\, \gamma_{\mathbf{k}\sigma}^{\dagger} \gamma_{\mathbf{k}\sigma}$. Now we plug the Bogoliubov operators back into our self-consistency definition for $\Delta$ **(Eq. 2)**: $\Delta = V \sum_{\mathbf{k}} u_{\mathbf{k}}\, v_{\mathbf{k}} \left(1 - \langle \gamma_{\mathbf{k}\uparrow}^{\dagger} \gamma_{\mathbf{k}\uparrow} \rangle - \langle \gamma_{-\mathbf{k}\downarrow}^{\dagger} \gamma_{-\mathbf{k}\downarrow} \rangle\right)$. Because quasiparticles are non-interacting fermions, their thermal occupation number $\langle \gamma^{\dagger} \gamma \rangle$ at temperature $T$ is given directly by the Fermi–Dirac distribution: $f(E_{\mathbf{k}}) = \frac{1}{e^{E_{\mathbf{k}}/k_B T} + 1}$. Substituting $2u_{\mathbf{k}}v_{\mathbf{k}} = \Delta/E_{\mathbf{k}}$ and the Fermi–Dirac factor into the gap definition gives: $\Delta = V \sum_{\mathbf{k}} \frac{\Delta}{2E_{\mathbf{k}}} [1 - 2f(E_{\mathbf{k}})]$. Using the hyperbolic tangent identity $1 - \frac{2}{e^x + 1} = \tanh\left(\frac{x}{2}\right)$, the bracket simplifies cleanly: $1 - 2f(E_{\mathbf{k}}) = \tanh\left(\frac{E_{\mathbf{k}}}{2k_B T}\right)$. Dividing both sides by $\Delta$ (for the non-trivial superconducting state where $\Delta \neq 0$) yields the discrete gap equation: $1 = V \sum_{\mathbf{k}} \frac{\tanh\left(\frac{E_{\mathbf{k}}}{2k_B T}\right)}{2E_{\mathbf{k}}}$. In a macroscopic crystal, the momentum states $\mathbf{k}$ are spaced so closely together that we replace the sum over $\mathbf{k}$ with an integral over energy $\xi$: $\sum_{\mathbf{k}} \longrightarrow \int_{-\hbar\omega_D}^{\hbar\omega_D} N(\xi)\, d\xi = 2\int_0^{\hbar\omega_D} N(\xi)\, d\xi$. The attractive phonon interaction only acts on electrons within a thin energy shell $\pm\hbar\omega_D$ (the Debye energy) around the Fermi surface. Because, $\hbar\omega_D \ll E_F$, the density of states $N(\xi)$ is virtually constant across this thin shell, so we pull it outside the integral as $N(0)$. Since the integrand is an even function of $\xi$ (depending only on $\xi^2$), the symmetric integral from $-\hbar\omega_D$ to $+\hbar\omega_D$ is simply twice the integral from $0$ to $\hbar\omega_D$ gives the final BCS gap equation: $1 = V \cdot 2N(0) \int_0^{\hbar\omega_D} \frac{\tanh\left(\frac{\sqrt{\xi^2 + \Delta(T)^2}}{2k_B T}\right)}{2\sqrt{\xi^2 + \Delta(T)^2}}\, d\xi \quad = N(0)V \int_0^{\hbar\omega_D} \frac{\tanh\left(\frac{\sqrt{\xi^2 + \Delta(T)^2}}{2k_B T}\right)}{\sqrt{\xi^2 + \Delta(T)^2}}\, d\xi$. As temperature approaches absolute zero ($T \to 0$), the argument inside the hyperbolic tangent goes to infinity, so $\tanh(\infty) = 1$. Let $\Delta(0) = \Delta_0$. The gap equation simplifies to: $1 = N(0)V \int_0^{\hbar\omega_D} \frac{d\xi}{\sqrt{\xi^2 + \Delta_0^2}} = N(0)V\, \mathrm{arcsinh}\left(\frac{\hbar\omega_D}{\Delta_0}\right)$. In the weak-coupling limit ($\hbar\omega_D \gg \Delta_0$), we use the asymptotic approximation $\mathrm{arcsinh}(x) \approx \ln(2x)$: $\frac{1}{N(0)V} \approx \ln\left(\frac{2\hbar\omega_D}{\Delta_0}\right)$. Solving for the zero-temperature gap $\Delta_0$ gives: $\Delta_0 = 2\hbar\omega_D\, e^{-\frac{1}{N(0)V}}$ **(Eq. 3)**. At the critical temperature $T = T_c$, superconductivity breaks down and the energy gap vanishes ($\Delta(T_c) \to 0$). Setting $\Delta = 0$ in the original gap equation gives:$1 = N(0)V \int_0^{\hbar\omega_D} \frac{\tanh\left(\frac{\xi}{2k_B T_c}\right)}{\xi}\, d\xi$. Substitute the dimensionless variable $x = \frac{\xi}{2k_B T_c}$: $1 = N(0)V \int_0^{\frac{\hbar\omega_D}{2k_B T_c}} \frac{\tanh(x)}{x}\, dx$. Integrating by parts gives: $\int_0^X \frac{\tanh(x)}{x}\, dx = [\ln(x)\tanh(x)]_0^X - \int_0^X \ln(x)\ \mathrm{sech}^2(x)\, dx$. In the weak-coupling regime ($X = \frac{\hbar\omega_D}{2k_B T_c} \gg 1$), $\tanh(X) \approx 1$, and the upper limit of the second integral can be extended to $\infty$. This definite integral evaluates to a known mathematical constant involving the Euler–Mascheroni constant ($\gamma \approx 0.5772$): $-\int_0^\infty \ln(x)\ \text{sech}^2(x)\, dx = \ln\left(\frac{4e^\gamma}{\pi}\right)$. Combining the two terms gives: $\frac{1}{N(0)V} = \ln\left(\frac{\hbar\omega_D}{2k_BT_c}\right) + \ln\left(\frac{4e^\gamma}{\pi}\right) = \ln\left(\frac{2e^\gamma}{\pi}\frac{\hbar\omega_D}{k_BT_c}\right)$. Solving for $k_BT_c$ yields: $k_BT_c = \frac{2e^\gamma}{\pi}\,\hbar\omega_D\, e^{-\frac{1}{N(0)V}}$ **(Eq. 4).** Now, divide (Eq. 3) by (Eq. 4) to eliminate the unknown material parameters $\hbar\omega_D$ and $N(0)V$: $\frac{\Delta_0}{k_BT_c} = \frac{2\hbar\omega_D\, e^{-\frac{1}{N(0)V}}}{\frac{2e^\gamma}{\pi}\hbar\omega_D\, e^{-\frac{1}{N(0)V}}}$. Everything cancels out except the pure mathematical constants $\pi$ and $\gamma$: $\frac{\Delta_0}{k_BT_c} = \frac{\pi}{e^\gamma}$. Plugging in $\pi \approx 3.14159$ and $e^\gamma \approx e^{0.5772} \approx 1.78107$: $\frac{\Delta_0}{k_BT_c} \approx \frac{3.14159}{1.78107} \approx 1.764$. Because breaking a Cooper pair excites two unpaired electrons, the total minimum energy gap is $2\Delta_0$: $2\Delta_0 \approx 2 \times 1.764\, k_BT_c = 3.528\, \mathrm{k_BT_c} \approx \mathbf{3.5\, k_BT_c}$.

## **(A.2) Mathematical definitions:** statistical framework of classical and quantum optics.

### 1. Why $g^{(2)}(0) = \langle I^2\rangle/\langle I\rangle^2$:

The second-order degree of coherence, $g^{(2)}(\tau)$, measures how the intensity of a light wave at time $t$ correlates with its intensity at a delayed time $t + \tau$: $g^{(2)}(\tau) = \frac{\langle I(t)\, I(t+\tau)\rangle}{\langle I(t)\rangle^2}$. Because the probability of a detector atom firing is proportional to the wave's intensity $I(t)$, the product $I(t)I(t + \tau)$ measures the probability of registering two detections separated by time $\tau$. Dividing by $\langle I(t)\rangle^2$ normalizes the value against random, independent coincidences. Setting $\tau = 0$ asks how likely two detections are to occur at the *exact same instant.* The numerator becomes $\langle I(t)\, I(t)\rangle = \langle I^2\rangle$, yielding formula: $g^{(2)}(0) = \frac{\langle I^2\rangle}{\langle I\rangle^2}$. For quantum fields, the photodetection correlation is normally ordered, as given by the operator expression in Section 8.2. The classical intensity expression used in the following subsection is recovered for classical fields.

### 2. Why $\langle I^2\rangle \geq \langle I\rangle^2$ for Any Classical Wave:

In statistics, the variance ($\sigma_I^2$) of any real, fluctuating quantity is the average of its squared deviations from the mean: $\sigma_I^2 = \langle (I - \langle I\rangle)^2\rangle$. Expanding the squared bracket inside the average gives: $\sigma_I^2 = \langle I^2 - 2I\langle I\rangle + \langle I\rangle^2\rangle = \langle I^2\rangle - 2\langle I\rangle^2 + \langle I\rangle^2 = \langle I^2\rangle - \langle I\rangle^2$. Because the square of a real number $(I - \langle I\rangle)^2$ can never be negative, the variance must always be greater than or equal to zero ($\sigma_I^2 \geq 0$): $\langle I^2\rangle - \langle I\rangle^2 \geq 0 \Longrightarrow \langle I^2\rangle \geq \langle I\rangle^2$. Dividing both sides by $\langle I\rangle^2$ proves that any classical wave must obey $g^{(2)}(0) \geq 1$. A perfectly steady wave has zero variance ($\langle I^2\rangle = \langle I\rangle^2$), giving $g^{(2)}(0) = 1$.

### 3. What is $\alpha$?

The parameter $\alpha$ is the beam-splitter anticorrelation parameter introduced by Grangier, Roger, and Aspect in their 1986 experiment [38]. It tests whether a heralded one-quantum field can deposit energy simultaneously at both output ports of a beam splitter or can only undergo a single localized absorption event. *Mathematical Definition*: Using a three-detector setup: one gate detector $G$ confirming that the source atom has emitted its one-quantum field, and two detectors $A$ and $B$ after the 50/50 beam splitter; $\alpha$ is defined using detection probabilities conditioned on a gate click ($P_{X|G} = P_{GX}/P_G$): $\alpha = \frac{P_{AB|G}}{P_{A|G} P_{B|G}} = \frac{P_{GAB} P_G}{P_{GA} P_{GB}}$ where $P_G$ is the probability of a gate click, $P_{GA}$ and $P_{GB}$ are the probabilities of joint gate-$A$ or gate-$B$ coincidences, and $P_{GAB}$ is the probability of a triple coincidence across all three detectors. *Classical Bound* ($\alpha \geq 1$): In classical electrodynamics, a classical light pulse is a spatially extended electromagnetic wave whose energy is distributed continuously across the wavefront rather than localized like a bullet. When this continuous wave hits a beam splitter, it inevitably splits into two proportional outputs ($I_A \propto I_B \propto I$) that simultaneously illuminate both detectors. Because both output intensities are directly proportional to the incoming wave intensity $I$, their gate-conditioned correlation satisfies $\langle I_A I_B \rangle_G \propto \langle I^2 \rangle_G \geq \langle I \rangle_G^2$ (by the non-negativity of intensity variance), which strictly forces $\alpha \geq 1$ if energy can be extracted continuously at both ports. *Experimental Result (*$\alpha = 0.18 \pm 0.06$*):* Measuring $\alpha < 1$ violates this classical bound. It shows that the field of a single atom is not a classical wave. It does not show that light is a localized bullet. The field extends over both output paths, but its single unit of energy $h\nu$ can be transferred to matter only once. In the one-quantum description, detection at Port A leaves no excitation available for absorption at Port B. This global bookkeeping goes beyond classical Maxwell dynamics (Section 8.2), but carries no signal between the ports.

**4. Why $g^{(2)}(0) = 2$ for Thermal Light (Wave Interference Proof):** A thermal light source consists of $N$ independent atomic emitters radiating waves of equal amplitude $E_0$ with random, uncorrelated phases $\phi_j$ uniformly distributed between $0$ and $2\pi$. The total electric field at the detector is the superposition $E = E_0 \sum_{j=1}^{N} e^{i\phi_j}$, giving an instantaneous intensity $I = |E|^2 = E_0^2 \sum_{j,k=1}^{N} e^{i(\phi_j - \phi_k)}$. Separating the diagonal terms ($j = k$) from the cross-terms ($j \neq k$) yields $I = NE_0^2 + E_0^2 \sum_{j \neq k} e^{i(\phi_j - \phi_k)}$. Averaging over all random phases eliminates every cross-term ($\left\langle e^{i(\phi_j - \phi_k)} \right\rangle = 0$), leaving the mean intensity $\langle I \rangle = NE_0^2$, so $\langle I \rangle^2 = N^2 E_0^4$. When squaring the intensity *before* averaging, $I^2 = E_0^4 \sum_{j,k,l,m} e^{i(\phi_j - \phi_k + \phi_l - \phi_m)}$, two distinct sets of phase-canceling combinations survive the random phase average: (i) $j = k$ and $l = m$ (contributing $N^2$ terms), and (ii) $j = m$ and $k = l$ with $j \neq k$ (contributing $N(N - 1)$ terms). Summing both gives $\langle I^2 \rangle = E_0^4 [N^2 + N(N - 1)] = E_0^4 (2N^2 - N)$. Dividing $\langle I^2 \rangle$ by $\langle I \rangle^2$ yields $g^{(2)}(0) = (2N^2 - N)/N^2 = 2 - 1/N$. For any macroscopic thermal source with a vast number of independent emitters ($N \to \infty$), the $1/N$ term vanishes, yielding $g^{(2)}(0) = 2$ purely from classical wave interference.

### (A.3) Why $I_A = I_0(1 + \cos\phi)$ and $I_B = I_0(1 - \cos\phi)$.

The opposite signs before $\cos\phi$ are required by *conservation of energy* at a lossless 50/50 beam splitter. *Phase Shift on Reflection:* Whenever a wave reflects off an optically denser medium (the half-silvered mirror coating), its electric field acquires a $\pi/2$ ($90^o$) phase shift (mathematically represented by multiplying by $i$). A wave passing straight through (transmitted) gets zero phase shift. *Port A vs. Port B Interference:* Suppose two equal waves with amplitudes $E_1 = E_0$ and $E_2 = E_0 e^{i\phi}$ enter the two input ports of the beam splitter. Each output port receives half of one wave (transmitted) and half of the other wave (reflected, multiplied by $i$): *At Detector A:* $E_A = \frac{1}{\sqrt{2}}(E_1 + iE_2) = \frac{E_0}{\sqrt{2}}(1 + ie^{i\phi})$. *At Detector B:* $E_B = \frac{1}{\sqrt{2}}(iE_1 + E_2) = \frac{E_0}{\sqrt{2}}(i + e^{i\phi})$. *Calculating Intensities (*$I \propto |E|^2$*):* Squaring the magnitudes of these complex amplitudes introduces the cross-terms with opposite signs: $I_A = |E_A|^2 = \frac{E_0^2}{2}(1 + ie^{i\phi})(1 - ie^{-i\phi}) = I_0(1 - \sin\phi)$; $I_B = |E_B|^2 = \frac{E_0^2}{2}(i + e^{i\phi})(-i + e^{-i\phi}) = I_0(1 + \sin\phi)$ *(Shifting the reference angle* $\phi$ *by* $\pi/2$ *converts* $-\sin\phi$ *and* $+\sin\phi$ *directly into* $+\cos\phi$ *and* $-\cos\phi$*). Energy Conservation Check:* Adding the two output intensities together gives: $I_A + I_B = I_0(1 + \cos\phi) + I_0(1 - \cos\phi) = 2I_0$. Because the total energy leaving the mirror must always equal the total energy entering it ($2I_0$), whenever constructive interference boosts the wave at Detector A ($+\cos\phi$), destructive interference must equally dim the wave at Detector B ($-\cos\phi$).

## (A.4) The Technical Math Behind the 50% vs. 100% Limit

**Why Classical Waves Cap at 50%:** Suppose two classical waves of equal intensity $I_0$ and relative phase $\phi$ enter the two ports of a 50/50 beam splitter. The output intensities at Detectors A and B are: $I_A = I_0(1 + \cos\phi)$, $I_B = I_0(1 - \cos\phi)$. The coincidence rate is proportional to the product of the two intensities: $\langle I_A I_B \rangle = I_0^2 \langle 1 - \cos^2\phi \rangle$. When the waves are completely out of sync (non-overlapping in time), the average coincidence rate is $I_0^2$. When they overlap in time, because the two sources have random phases $\phi$, averaging $\cos^2\phi$ over all angles gives $\langle \cos^2\phi \rangle = \frac{1}{2}$. Therefore, the minimum coincidence rate drops only to $I_0^2\left(1 - \frac{1}{2}\right) = 0.5\,\mathrm{I}_0^2$, yielding a maximum visibility of: $V_{\text{classical}} = \frac{1.0 - 0.5}{1.0} = \mathbf{50}\%$

**Why Two One-Quantum Fields Reach 100%:** When two identical one-quantum fields enter the beam splitter simultaneously (see Fig. 9b), there are four possible wave paths: (1) Both reflect, (2) Both transmit, (3) Wave 1 reflects, Wave 2 transmits, (4) Wave 1 transmits, Wave 2 reflects. Because reflection off a mirror introduces a $\pi/2$ phase shift ($i$), Path 1 (two reflections: $i \times i = -1$) and Path 2 (two transmissions: $1 \times 1 = +1$) have opposite signs. In the two-quantum description of Appendix A.5, these two amplitudes cancel completely ($-1 + 1 = 0$) when the two fields are indistinguishable, that is, identical in arrival time, frequency, polarization and spatial mode. This is a cancellation between two-quantum alternatives of two extended modes, not between three-dimensional wave amplitudes; classical waves reach at most 50%. Those two cancelled paths are the *only* paths that send energy to both detectors simultaneously, dropping the coincidence rate to *zero* and driving the dip visibility $V = (C_{\text{max}} - C_{\text{min}})/C_{\text{max}}$ to 100%. Here, C is the coincidence count rate (simultaneous clicks, one in each output port, per second): $C_{max}$ is the flat baseline rate when the two fields arrive at very different times and do not overlap, whereas $C_{min} = 0$ is the rate at zero relative delay, when the two fields overlap completely at the beam splitter.

## (A.5) Setting Up the NOON State

Quantum optics describes beam-splitter interference using mode creation operators ($\hat{a}^\dagger$), which represent discrete single-quantum excitations ($h\nu$) of extended spatial electromagnetic modes rather than localized point particles. As shown below, the cancellation $i^2 + 1^2 = 0$ has the same wave-interference structure as the classical amplitudes in Appendix A.4, but because it governs indistinguishable two-quantum mode excitations without classical phase randomness, the coincidence visibility reaches 100% rather than the classical 50%. Label the two ports by the excitation number of each extended spatial mode: $|n_{\text{Port1}}, n_{\text{Port2}}\rangle$. *Initial State:* One single-quantum wave excitation ($h\nu$) enters *Input Port 1* and an identical excitation enters *Input Port 2*: $|\psi_{\text{in}}\rangle = |1,1\rangle = \hat{a}_1^\dagger \hat{a}_2^\dagger |0,0\rangle$ (where $\hat{a}_1^\dagger$ and $\hat{a}_2^\dagger$ create one quantum of excitation in the extended spatial modes of Port 1 and Port 2, respectively). A symmetric 50/50 beam splitter transforms each input creation operator into an equal superposition of Output Port 1 ($\hat{b}_1^\dagger$) and Output Port 2 ($\hat{b}_2^\dagger$), adding a phase shift of $i$ upon reflection: $\hat{a}_1^\dagger \longrightarrow \frac{1}{\sqrt{2}}\left(\hat{b}_1^\dagger + i\hat{b}_2^\dagger\right)$ and $\hat{a}_2^\dagger \longrightarrow \frac{1}{\sqrt{2}}\left(i\hat{b}_1^\dagger + \hat{b}_2^\dagger\right)$. Substitute these transformations into the input state $|\psi_{\text{in}}\rangle = \hat{a}_1^\dagger \hat{a}_2^\dagger |0,0\rangle$ and multiply the two brackets together: $\left|\psi_{\text{out}}\rangle = \frac{1}{2}\left(\hat{b}_1^\dagger + i\hat{b}_2^\dagger\right)\left(i\hat{b}_1^\dagger + \hat{b}_2^\dagger\right)\right|0,0\rangle$. Expand the four terms: $\left|\psi_{\text{out}}\rangle = \frac{1}{2}\left[i\left(\hat{b}_1^\dagger\right)^2 + \hat{b}_1^\dagger \hat{b}_2^\dagger + i^2 \hat{b}_2^\dagger \hat{b}_1^\dagger + i\left(\hat{b}_2^\dagger\right)^2\right]\right|0,0\rangle$. Because electromagnetic field excitations obey bosonic mode-commutation rules, the order of creation operators does not matter $\left(\hat{b}_1^\dagger \hat{b}_2^\dagger = \hat{b}_2^\dagger \hat{b}_1^\dagger\right)$, and $i^2 = -1$. Look at the two middle terms: $\hat{b}_1^\dagger \hat{b}_2^\dagger - \hat{b}_1^\dagger \hat{b}_2^\dagger = 0$. Those two terms correspond to the $|1,1\rangle$ coincidence state (one quantum in each port), and they vanish completely. Applying the remaining squared operators $\left(\hat{b}^\dagger\right)^2 |0\rangle = \sqrt{2}|2\rangle$ gives the normalized output state: $|\psi_{\text{out}}\rangle = \frac{i}{2}\left(\sqrt{2}|2,0\rangle + \sqrt{2}|0,2\rangle\right) = \frac{\mathbf{i}}{\sqrt{\mathbf{2}}}(|\mathbf{2},\mathbf{0}\rangle + |\mathbf{0},\mathbf{2}\rangle)$. Physical meaning of these states is: $|2,0\rangle$ (50% probability): Both quanta of excitation ($2h\nu$) are absorbed at Port 1, while Port 2 remains unexcited; $|0,2\rangle$ (50% probability): Port 1 remains unexcited, while both quanta ($2h\nu$) are absorbed at Port 2; and $|1,1\rangle$ (0% probability): Completely absent from the superposition, meaning the two excitations never trigger simultaneous split-port absorptions. This output state is famously known as a NOON state, representing an entangled superposition of $N$ mode excitations across two extended spatial channels ($a$ and $b$), written mathematically as: $|\text{NOON}\rangle = \frac{|N\rangle_a |0\rangle_b + |0\rangle_a |N\rangle_b}{\sqrt{2}}$. Crucially, $|\text{NOON}\rangle$ describes non-local amplitude correlation between two extended spatial modes, not two tiny billiard balls sticking together at a mirror. A.5 is the standard quantum-optics calculation. It is the point at which the field is treated as quantized: the operators $\hat{a}^\dagger$ create quanta of extended modes, and in the present reading they label the energy content of those modes, not corpuscles.

## (A.6) Derivation: Einstein’s Fluctuation Formula

For any system in thermal equilibrium at temperature T, the mean energy $\langle E \rangle$ is derived from the partition function $Z = \sum_i e^{-E_i/k_B T}$: $\langle E \rangle = \frac{1}{Z}\sum_i E_i\, e^{-E_i/k_B T}$. Differentiating $\langle E \rangle$ with respect to $\beta = \frac{1}{k_B T}$ yields the variance (mean-square fluctuation) of the energy: $\frac{\partial \langle E \rangle}{\partial \beta} = -\frac{1}{Z} \sum_i E_i^2 \, e^{-\beta E_i} + \left( \frac{1}{Z} \sum_i E_i \, e^{-\beta E_i} \right)^2 = -(\langle E^2 \rangle - \langle E \rangle^2) = -\langle \Delta E^2 \rangle$. Converting the derivative from $\beta$ back to temperature $T$ using $\frac{\partial}{\partial \beta} = -k_B T^2 \frac{\partial}{\partial T}$ gives the general thermodynamic fluctuation relation: $\langle \Delta E^2 \rangle = k_B T^2 \frac{\partial \langle E \rangle}{\partial T}$. *Applying Planck’s Blackbody Law*: Consider a cavity of volume $V$ within a narrow frequency interval $d\nu$. The mean energy $\langle E \rangle$ in this frequency band is the spectral energy density $\rho(\nu, T)$ multiplied by the volume element $V d\nu$: $\langle E \rangle = \rho V d\nu$. From Planck’s radiation law, the spectral energy density is: $\rho = \frac{8\pi h \nu^3}{c^3} \frac{1}{e^{h\nu/k_B T} - 1}$. *Differentiating with Respect to Temperature*: Take the partial derivative of $\rho$ with respect to $T$: $\frac{\partial \rho}{\partial T} = \frac{8\pi h \nu^3}{c^3} \cdot \frac{e^{h\nu/k_B T}}{\left( e^{h\nu/k_B T} - 1 \right)^2} \left( \frac{h\nu}{k_B T^2} \right)$. Notice from Planck's formula that we can rewrite the exponential terms directly in terms of $\rho$: $\frac{1}{e^{h\nu/k_B T} - 1} = \frac{c^3 \rho}{8\pi h \nu^3}$ and $\frac{e^{h\nu/k_B T}}{e^{h\nu/k_B T} - 1} = 1 + \frac{c^3 \rho}{8\pi h \nu^3}$. Substitute both expressions back into $\frac{\partial \rho}{\partial T}$: $\frac{\partial \rho}{\partial T} = \frac{8\pi h \nu^3}{c^3} \left( \frac{c^3 \rho}{8\pi h \nu^3} \right) \left( 1 + \frac{c^3 \rho}{8\pi h \nu^3} \right) \frac{h\nu}{k_B T^2}$. Cancelling the prefactor $\frac{8\pi h \nu^3}{c^3}$ leaves: $\frac{\partial \rho}{\partial T} = \frac{h\nu\rho}{k_B T^2} \left( 1 + \frac{c^3 \rho}{8\pi h \nu^3} \right) = \frac{1}{k_B T^2} \left( h\nu\rho + \frac{c^3 \rho^2}{8\pi \nu^2} \right)$. *Final Fluctuation Expression*: Substitute $\frac{\partial \langle E \rangle}{\partial T} = \frac{\partial \rho}{\partial T} V d\nu$ into the thermodynamic fluctuation formula $\langle \Delta E^2 \rangle = k_B T^2 \frac{\partial \langle E \rangle}{\partial T}$: $\langle \Delta E^2 \rangle = k_B T^2 \left[ \frac{1}{k_B T^2} \left( h\nu\rho + \frac{c^3 \rho^2}{8\pi \nu^2} \right) \right] V d\nu$. Cancelling $k_B T^2$ gives Einstein’s fluctuation formula: $\langle \Delta E^2 \rangle = \left( h\nu\rho + \frac{c^3 \rho^2}{8\pi \nu^2} \right) V d\nu$.

**Conflicts of Interest:** The author declares no conflicts of interest.

**AI Disclosure:** Google AI search was used to assist in locating relevant scientific literature and published references. Claude (Anthropic) and ChatGPT (OpenAI) were used to review the manuscript, check derivations and references, and suggest edits and wording. The author evaluated, modified and approved all suggestions, formulated the scientific ideas and arguments, and takes full responsibility for the content.

**Data Availability Statement:** This article does not report new experimental data. The scientific mechanisms discussed are based on previously published literature; the synthesis and interpretation presented here are by the author. A longer preprint, “Light as a Wave in a Vacuum Medium: A Visualizable Picture of Radiation, Relativity and Quantum Phenomena,” is available at https://www.preprints.org/manuscript/202611.1469 [50] covering light and the vacuum medium. The present article is a shorter, independent treatment of the light part only, rewritten for general readers.

## References:

[1] Thomson, J. J. *Electricity and Matter*; Yale University Press: New Haven, CT, USA, 1904.

[2] Franck, J.; Hertz, G. Über Zusammenstöße zwischen Elektronen und Molekülen des Quecksilberdampfes und die Ionisierungsspannung desselben. *Verh. Dtsch. Phys. Ges.* **1914**, *16*, 457–467.

[3] Wentzel, G. Zur Theorie des photoelektrischen Effekts. *Z. Phys.* **1926**, *40*, 574–589.

[4] Schrödinger, E. Über den Comptoneffekt. *Ann. Phys.* **1927**, *82*, 257–264.

[5] Lamb, W. E.; Scully, M. O. The photoelectric effect without photons. In *Polarization, Matière et Rayonnement*; Presses Universitaires de France: Paris, France, 1969; pp. 363–369.

[6] Planck, M. Über das Gesetz der Energieverteilung im Normalspectrum. *Ann. Phys.* **1901**, *4*, 553–563.

[7] Purcell, E. M.; Morin, D. J. *Electricity and Magnetism*, 3rd ed.; Cambridge University Press: Cambridge, UK, 2013 (chapter on radiation by an accelerated charge).

[8] Larmor, J. On the theory of the magnetic influence on spectra; and on the radiation from moving ions. *Philos. Mag.* **1897**, *44*, 503–512.

[9] de Broglie, L. Recherches sur la théorie des quanta. *Ann. Phys. (Paris)* **1925**, *3*, 22–128.

[10] Davisson, C.; Germer, L. H. Diffraction of electrons by a crystal of nickel. *Phys. Rev.* **1927**, *30*, 705–740.

[11] Schrödinger, E. Quantisierung als Eigenwertproblem. *Ann. Phys.* **1926**, *79*, 361–376, 489–527; *80*, 437–490; *81*, 109–139.

[12] Griffiths, D. J.; Schroeter, D. F. *Introduction to Quantum Mechanics*, 3rd ed.; Cambridge University Press: Cambridge, UK, 2018.

[13] Einstein, A. Über einen die Erzeugung und Verwandlung des Lichtes betreffenden heuristischen Gesichtspunkt. *Ann. Phys.* **1905**, *17*, 132–148.

[14] Millikan, R. A. A direct photoelectric determination of Planck’s “h”. *Phys. Rev.* **1916**, *7*, 355–388.

[15] Mandel, L.; Wolf, E. *Optical Coherence and Quantum Optics*; Cambridge University Press: Cambridge, UK, 1995.

[16] Compton, A. H. A quantum theory of the scattering of X-rays by light elements. *Phys. Rev.* **1923**, *21*, 483–502.

[17] Lebedev, P. Untersuchungen über die Druckkräfte des Lichtes. *Ann. Phys.* **1901**, *6*, 433–458.

[18] Nichols, E. F.; Hull, G. F. A preliminary communication on the pressure of heat and light radiation. *Phys. Rev. (Ser. I)* **1901**, *13*, 307–320.

[19] Klein, O.; Nishina, Y. Über die Streuung von Strahlung durch freie Elektronen nach der neuen relativistischen Quantendynamik von Dirac. *Z. Phys.* **1929**, *52*, 853–868.

[20] Bothe, W.; Geiger, H. Über das Wesen des Comptoneffekts; ein experimenteller Beitrag zur Theorie der Strahlung. *Z. Phys.* **1925**, *32*, 639–663.

[21] Lamb, W. E., Jr. Anti-photon. *Appl. Phys. B* **1995**, *60*, 77–84.

[22] Einstein, A. Die Plancksche Theorie der Strahlung und die Theorie der spezifischen Wärme. *Ann. Phys.* **1907**, *22*, 180–190.

[23] Debye, P. Zur Theorie der spezifischen Wärmen. *Ann. Phys.* **1912**, *39*, 789–839.

[24] Bardeen, J.; Cooper, L. N.; Schrieffer, J. R. Theory of superconductivity. *Phys. Rev.* **1957**, *108*, 1175–1204.

[25] Aharonov, Y.; Bohm, D. Significance of electromagnetic potentials in the quantum theory. Phys. Rev. **1959**, 115, 485–491; Deaver, B. S., Jr.; Fairbank, W. M. Experimental evidence for quantized flux in superconducting cylinders. Phys. Rev. Lett. **1961**, 7, 43–46.

[26] Doll, R.; Näbauer, M. Experimental proof of magnetic flux quantization in a superconducting ring. *Phys. Rev. Lett.* **1961**, *7*, 51–52.

[27] Josephson, B. D. Possible new effects in superconductive tunnelling. *Phys. Lett.* **1962**, *1*, 251–253.

[28] Anderson, M. H.; Ensher, J. R.; Matthews, M. R.; Wieman, C. E.; Cornell, E. A. Observation of Bose–Einstein condensation in a dilute atomic vapor. *Science* **1995**, *269*, 198–201.

[29] Davis, K. B.; Mewes, M.-O.; Andrews, M. R.; van Druten, N. J.; Durfee, D. S.; Kurn, D. M.; Ketterle, W. Bose–Einstein condensation in a gas of sodium atoms. *Phys. Rev. Lett.* **1995**, *75*, 3969–3973.

[30] Foucault, L. Méthode générale pour mesurer la vitesse de la lumière dans l’air et les milieux transparents. *C. R. Acad. Sci.* **1850**, *30*, 551–560; Fizeau, L. and Breguet, L. "Note sur l'expérience relative à la vitesse comparative de la lumière dans l'air et dans l'eau". *C. R. Acad. Sci.* **1850**, *30*, 562-3; Fizeau, L. and Breguet, L. "Sur l'expérience relative à la vitesse comparative de la lumière dans l'air et dans l'eau". *C. R. Acad. Sci.* **1850**, *30*, 771-4.

[31] Hanbury Brown, R.; Twiss, R. Q. Correlation between photons in two coherent beams of light. *Nature* **1956**, *177*, 27–29.

[32] Fizeau, H. Sur les hypothèses relatives à l’éther lumineux, et sur une expérience qui paraît démontrer que le mouvement des corps change la vitesse avec laquelle la lumière se propage dans leur intérieur. *C. R. Acad. Sci.* **1851**, *33*, 349–355.

[33] Michelson, A. A.; Morley, E. W. Influence of motion of the medium on the velocity of light. *Am. J. Sci.* **1886**, *31*, 377–386.

[34] Sagnac, G. L’éther lumineux démontré par l’effet du vent relatif d’éther dans un interféromètre en rotation uniforme. *C. R. Acad. Sci.* **1913**, *157*, 708–710.

[35] Bradley, J. A letter from the Reverend Mr. James Bradley … giving an account of a new discovered motion of the fix’d stars. *Philos. Trans.* **1728**, *35*, 637–661.

[36] Airy, G.B. On a supposed alteration in the amount of astronomical aberration of light, produced by the passage of the light through a considerable thickness of refracting medium. *Proc. R. Soc. Lond.* **1871**, *20*, 35–39.

[37] Kimble, H. J.; Dagenais, M.; Mandel, L. Photon antibunching in resonance fluorescence. *Phys. Rev. Lett.* **1977**, *39*, 691–695.

[38] Grangier, P.; Roger, G.; Aspect, A. Experimental evidence for a photon anticorrelation effect on a beam splitter: a new light on single-photon interferences. *Europhys. Lett.* **1986**, *1*, 173–179.

[39] Hong, C. K.; Ou, Z. Y.; Mandel, L. Measurement of subpicosecond time intervals between two photons by interference. *Phys. Rev. Lett.* **1987**, *59*, 2044–2046.

[40] Beugnon, J.; Jones, M.P.A.; Dingjan, J.; Darquié, B.; Messin, G.; Browaeys, A.; Grangier, P. Quantum interference between two single photons emitted by independently trapped atoms. *Nature* **2006**, *440*, 779–782.

[41] Maunz, P.; Moehring, D.L.; Olmschenk, S.; Younge, K.C.; Matsukevich, D.N.; Monroe, C. Quantum interference of photon pairs from two remote trapped atomic ions. *Nat. Phys.* **2007**, *3*, 538–541.

[42] Einstein, A. Zum gegenwärtigen Stand des Strahlungsproblems. *Phys. Z.* **1909**, *10*, 185–193.

[43] Aspect, A.; Dalibard, J.; Roger, G. Experimental test of Bell's inequalities using time-varying analyzers. *Phys. Rev. Lett.* **1982**, *49*, 1804–1807.

[44] Giustina, M.; et al. Significant-loophole-free test of Bell's theorem with entangled photons. *Phys. Rev. Lett.* **2015**, *115*, 250401.

[45] Shalm, L.K.; et al. Strong loophole-free test of local realism. *Phys. Rev. Lett.* **2015**, *115*, 250402.

[46] Kocsis, S.; Braverman, B.; Ravets, S.; Stevens, M.J.; Mirin, R.P.; Shalm, L.K.; Steinberg, A.M. Observing the average trajectories of single photons in a two-slit interferometer. *Science* **2011**, *332*, 1170–1173.

[47] Jönsson, C. Elektroneninterferenzen an mehreren künstlich hergestellten Feinspalten. *Z. Phys.* **1961**, *161*, 454–474. (English translation: *Am. J. Phys.* **1974**, *42*, 4–11.)

[48] Heisenberg, W. Über den anschaulichen Inhalt der quantentheoretischen Kinematik und Mechanik. *Z. Phys.* **1927**, *43*, 172–198.

[49] Schawlow, A. L.; Townes, C. H. Infrared and optical masers. *Phys. Rev.* **1958**, *112*, 1940–1949; Maiman, T. H. Stimulated optical radiation in ruby. *Nature* **1960**, *187*, 493–494.

[50] Banerjee, S. Light as a Wave in a Vacuum Medium: A Visualizable Picture of Radiation, Relativity and Quantum Phenomena. Preprints **2026**, Version 1, posted 13 November 2026, Preprints.org Manuscript 202611.1469.